\documentclass[manuscript,screen]{acmart}
\usepackage{booktabs}
\usepackage{threeparttable}
\usepackage{subcaption}

\usepackage{enumitem}
\usepackage{colortbl}

\definecolor{rq1}{HTML}{147D77}
\definecolor{rq1border}{HTML}{89BDB7}
\definecolor{rq1fill}{HTML}{E4F5F3}
\definecolor{rq1mid}{HTML}{B6DAD5}
\definecolor{rq2}{HTML}{AB4D32}
\definecolor{rq2border}{HTML}{D1A599}
\definecolor{rq2fill}{HTML}{FDEDE9}
\definecolor{rq2mid}{HTML}{E9C9C0}
\definecolor{rq3}{HTML}{6B4690}
\definecolor{rq3border}{HTML}{BBA8CC}
\definecolor{rq3fill}{HTML}{F4EEFB}
\definecolor{rq3mid}{HTML}{D8CBE5}

\usepackage[skins,breakable]{tcolorbox}
\colorlet{takeawayhue}{rq1}
\newlist{takeawaylist}{itemize}{1}
\setlist[takeawaylist]{%
  nosep, leftmargin=1.1em, labelsep=0.45em, topsep=0pt, itemsep=1.5pt,
  label=\textcolor{takeawayhue}{\scriptsize$\blacktriangleright$}}
  
\tcbset{
  takeaway/rq1/.style={colback=rq1fill, colframe=rq1},
  takeaway/rq2/.style={colback=rq2fill, colframe=rq2},
  takeaway/rq3/.style={colback=rq3fill, colframe=rq3},
  takeawaybox/.style={
    enhanced, breakable, sharp corners,
    boxrule=0pt, leftrule=2pt, boxsep=0pt,
    left=6pt, right=5pt, top=4pt, bottom=4pt,
    before skip=7pt plus 2pt, after skip=7pt plus 2pt,
    fontupper=\small,
    before upper={\colorlet{takeawayhue}{#1}%
      \textbf{\textcolor{#1}{Takeaway}}\par\vspace{2.5pt}%
      \begin{takeawaylist}},
    after upper={\end{takeawaylist}},
  }
}
\newtcolorbox{takeaway}[1][rq1]{takeawaybox=#1, takeaway/#1}

\usepackage{xcolor}
\AtBeginDocument{%
  }

\copyrightyear{2027}
\acmYear{2027}
\setcopyright{cc}
\setcctype{by}
\acmConference[CHI '27]{Proceedings of the 2027 CHI Conference on Human Factors in Computing Systems}{May 10--14, 2027}{Pittsburgh, USA}
\acmBooktitle{Proceedings of the 2027 CHI Conference on Human Factors in Computing Systems (CHI '27), May 10--14, 2027, Pittsburgh, USA}
\acmDOI{}
\acmISBN{}
\makeatletter
\newcommand{\correspondingauthor}{%
  \g@addto@macro\addresses{\@correspondingauthormark}}
\def\@correspondingauthormark{\g@addto@macro\@currentauthors{%
  \advance\hfuzz by 5pt\relax\textsuperscript{*}\relax}}
\patchcmd{\maketitle}{\setcounter{footnote}{0}}{\setcounter{footnote}{1}}{}{%
  \ClassError{acmart}{Could not reserve footnote 1 for the corresponding author}{}}
\g@addto@macro\@titlenotes{\footnotetext[1]{Corresponding author}}
\AtBeginMaketitle{\setcounter{footnote}{1}}
\makeatother

\begin{document}

\title[Source Presentation Effects in AI-Assisted Fact-Checking of Political News]{Source Presentation Effects in AI-Assisted Fact-Checking of Political News: Impacts on Transparency, Fairness, and Effectiveness}

\author{Jiangen He}
\orcid{0000-0002-3950-6098}
\authornote{Both authors contributed equally to this research.}
\affiliation{%
  \department{School of Information Sciences}
  \institution{The University of Tennessee, Knoxville}
  \city{Knoxville}
  \state{Tennessee}
  \country{USA}}
\email{jiangen@utk.edu}

\author{Benjamin D. Horne}
\orcid{0000-0002-5779-3019}
\correspondingauthor
\authornotemark[2]
  \affiliation{%
  \department{School of Information Sciences}
  \institution{The University of Tennessee, Knoxville}
  \city{Knoxville}
  \state{Tennessee}
  \country{USA}}
\email{bhorne6@utk.edu}

\renewcommand{\shortauthors}{He and Horne}

\begin{abstract}
  Across two between-subjects studies (n=727), we examine how citations and their political congruence with users influence perceptions of LLM chatbots and the effectiveness of LLM-generated fact-checking information. We find that the presence of citations improves participants perceptions of the chatbot's transparency and fairness. However, the mere presence of citations does not improve the effectiveness of fact-checking information. That is, participants’ trust in true headlines and distrust in false headlines are similar regardless of whether citations were provided. While we find no evidence that the presence of citations impacts effectiveness, the political orientation of cited sources does. Fact-checking information was less effective when the chatbot cited sources politically incongruent with participants, and participants perceived the chatbot as less fair under these conditions. Together, our results demonstrate that LLMs can be persuasive fact-checkers, particularly when citing a politically balanced mixture of news sources.
\end{abstract}

\ccsdesc[500]{Human-centered computing~Empirical studies in HCI}
\ccsdesc[500]{Human-centered computing~User studies}
\ccsdesc[300]{Human-centered computing~Empirical studies in interaction design}

\keywords{LLM Fact-Checking, Transparency, Fairness, Trust, User Interface Design, Misinformation, Human-AI Interaction, Source Attribution}

\maketitle


\section{Introduction}
Large Language Models (LLMs), language models trained on massive amounts of data to generate human-like text, are increasingly being embedded into socio-technical systems. The most popular application of LLMs are as general-use, conversational chatbots that can answer questions with explanations and augment their training data through web search. These chatbots can operate as standalone tools (e.g. ChatGPT) or they can be embedded into other tools and platforms (e.g. Grok on Twitter/X) \cite{naveed2025comprehensive, renault2025grok}. While there are still many system-level design considerations for LLM applications that require more research and development, including human-in-the-loop oversight, robust evaluation pipelines, and safeguards against hallucinations, biases, and other information failures \cite{bommasani2021opportunities, weidinger2022taxonomy, rodriguez2026fallibility}, LLMs are already widely used \cite{faverio2025teens}. 

One emerging use case of conversational LLMs is fact-checking news \cite{deverna_fact-checking_2024, renault2025grok, he2026effectiveness, chan2026fake}. For instance, research suggest that the LLM chatbots embedded on X/Twitter, Grok and Perplexity, are not only being used for conversational purposes but also for fact-checking \cite{renault2025grok}. As put by \citet{renault2025grok}, there is growing bipartisan support for integrating LLM-based fact-checking into social media platforms. Some studies suggest that LLMs perform relatively well in fact-checking tasks. For example, general-use LLMs are moderately accurate at initial claim assessment \cite{hoes2023leveraging, kuznetsova2025generative}, particularly if augmented with other tools \cite{zhou2024correcting, deverna2026large}. Further, general-use LLMs perform well in the task of rating the credibility of news outlets \cite{yang2025accuracy}, although they ``struggle to infer political bias from news content alone'' \cite{dai2025media}. Despite these tools growing use as fact-checkers, our understanding of both the human-interaction with and the task-specific design of conversational LLMs for fact-checking are nascent and require further research.

Within this larger gap, a still understudied aspect of conversational LLMs is the impact of citations in their generated content. Specifically, how users interpret and rely on in-text citations is potentially a significant facet of trust in LLM-based fact-checking \cite{ding2025citations}. The majority of work so far has focused on \textit{how} LLMs generate citations in their outputs rather than examining the \textit{impact} of those citations on users. For example, recent work on LLM-based search engines has examined the precision and recall of citations \cite{10.1609/aaai.v39i22.34550, mugaanyi2024evaluation} and the coverage and bias of citations \cite{zhang2025sourcecoveragecitationbias, dai2025media}. Of the research that has studied the impact of citations in LLM generated outputs on users, they have examined tasks other than fact-checking news and have mixed results. For instance, \citet{he2026not} studied users' perceptions of AI response quality during an essay writing task across varying citations interface designs, \citet{ding2025citations} studied the effect of citations on the perceived trustworthiness of AI chatbot responses in a generic question-answering task, and \citet{lenz2025effects} studied the effect of citations on the perceived trustworthiness of the AI chatbot itself in a political question-answering task. These works broadly suggest different results. \citet{ding2025citations} demonstrated that the presence of citations can significantly increase trust in the generated content. On the other hand, \citet{lenz2025effects} found that citations do \textit{not} significantly affect trust in the chatbot, and \citet{he2026not} showed that users infrequently engage with citations by conversational LLMs, suggesting that their effects on users' perceptions are limited. Given the differing tasks across these studies, it may be that the impact of citations in LLM outputs are context-specific.

In the task of fact-checking news, citations may be particularly impactful and have notably different effects than they do in other conversational LLM tasks. News consumers' perceptions about the credibility and fairness of news sources are well-established antecedents of trust in and consumption of news \cite{kang2011source, kalogeropoulos2019news, taneja2019people, ojala2021age, nelson2023only, blum2024partisan, eddy2025exploring}. Prior research has shown that the names of news outlets are often used heuristics for the quality of news content \cite{kang2011source, blum2024partisan}, and more broadly, that trust in information is influenced by trust in its source \cite{lucassen2012propensity}. In the realm of U.S. politics, trust and distrust of major news outlets can be clearly divided across partisanship (i.e., conservatives trust Fox News, liberals distrust Fox News) \cite{VarierHorne2025}, and partisans tend to get news from a concentrated group of trusted sources \cite{shearer2025political}. Hence, the news sources cited by conversational LLMs during fact-checking tasks may significantly impact users' perceptions of the chatbot as well as the impact of generated fact-checking information on users' trust in true and false news.

Since people are already using conversational LLMs to verify news, and news outlets play a critical role in shaping information trust, the impact of citations by conversational LLMs during fact-checking tasks deserves further study. Hence, in this paper, we ask two broad questions about the presentation of source citations in the context of fact-checking political news:

\textbf{RQ1:} How do differing presentations of source citations within fact-checking information from an LLM chatbot impact users' \textit{perceptions} of the chatbot's transparency, fairness, and trustworthiness?

\textbf{RQ2:} How do differing presentations of source citations within fact-checking information from an LLM chatbot impact the \textit{effectiveness} of fact-checking interventions, where an effective intervention decreases trust in false news and increases trust in true news relative to having no assistance?

Through these two research questions, this paper makes contributions to both the literature on conversational LLM design as well as to the literature on misinformation interventions. The first question expands the prior work on the impact of citations in conversational LLM responses by examining not only user's trust in the chatbot but also their perceptions of the chatbot's transparency and fairness, common antecedents of trust. Further, we ask this question within the context of fact-checking political news, a related but different task than the prior works. The second question expands the prior work on using conversational LLMs in fact-checking by examining the role of citations in fact-checking effectiveness.

We explore these questions through two between-subjects experiments that use a system that mirrors real-world use of conversational LLMs. We examine two axes of source presentation: (1) the \textit{presence} of source citations and (2) the political \textit{distribution} of source citations.

We find that citations increased perceived chatbot transparency and fairness but did not improve the effectiveness of generated fact-checking information. The political distribution of citations, however, mattered. Politically incongruent sources reduced both fact-checking effectiveness and perceived fairness. These effects were further moderated by participants' political congruency with the headlines being evaluated. Through a subsequent qualitative analysis of participants' reasoning, we find that while citations improve perceptions of transparency and fairness, developing trust in conversational LLMs requires continuing interactions over time. We further discuss these results, their implications, and directions for future work in this paper.



\section{Related Work}
Evaluating fact-checking information provided by conversational LLMs requires distinguishing between multiple objects of trust. First, users must evaluate the trustworthiness of the system itself. In this paper, we measure participants' perceptions of the AI chatbot's trustworthiness following their interaction with it. Second, interconnected with the first, users must evaluate the credibility of the information sources underlying the system's conclusions. This evaluation is particularly relevant with LLM-based systems where natural language outputs are generated from underlying data sources. In the context of our study, this involves trust in the specific news outlets cited by the chatbot, which concerns the experimental manipulation of the study. Third, users must evaluate the credibility of the information being fact-checked. Specifically, we examine participants' trust in each news headline as an indicator of the effectiveness of the fact-checking intervention relative to multiple controls.

Together, these three intertwined objects of trust inform the three areas of research on which our study draws. First, we build on the literature examining trust in AI and perceptions of information systems more broadly. Second, because our experimental manipulation involves the presentation of source citations, we engage with the literature on source cues, particularly as they relate to trust in news media. Finally, given our focus on fact-checking and participants' evaluations of news headlines, we draw on research concerning the psychology of misinformation and the effectiveness of misinformation interventions.

\subsection{Trust in AI and LLM-based Systems}

Trust in AI is influenced by several factors, including individual user characteristics, the nature of the task or informational context, and the characteristics of the AI system itself \cite{kaplan2023trust}. At the individual level, users' prior experiences with AI systems \cite{horowitz2021influences, horowitz2024adopting, kahr2024understanding, araujo2026unpacking} and preexisting attitudes towards AI \cite{ou2026trust} can influence their general propensity to trust AI-generated outputs. However, trust is also contingent on the specific context in which AI is used. For instance, through interviews with AI users, \citet{ou2026trust} found that the personal significance of the task influenced whether users accepted AI-generated outputs at face value or sought to verify their credibility.

Characteristics of the AI system itself have been identified as particularly important antecedents of trust in AI. In their meta-analysis, \citet{kaplan2023trust} distinguish between performance-based and attribute-based characteristics of AI which can influence trust. Performance-based factors, such as system reliability, relate to the AI's ability to consistently perform its intended functions. In contrast, attribute-based factors concern features of the AI system that may influence users' perceptions of its trustworthiness, such as anthropomorphism and communication style. Notably, attribute-based factors may influence trust independently of the system's actual performance. That is, the way an AI system communicates or presents information may impact users' perceptions of its trustworthiness, even when these characteristics do not necessarily reflect the accuracy or reliability of its outputs. For example, \citet{sun2026friendly} found that LLMs employing a neutral conversational demeanor, rather than a complimentary demeanor, were more trusted when adapting their stance to align with users' opinions. Similarly, as discussed in the introduction of this paper, \citet{ding2025citations} found that users' trust in responses from a question-answering chatbot significantly increased when citations were present, even when those citations were random.

\subsubsection{Transparency as an Antecedent of Trust in AI}
Among the various AI attributes that may influence trust, transparency is particularly relevant to this study's examination of citations in AI-generated outputs. Transparency generally refers to the extent to which the operations, data sources, and logic of an information system are open, understandable, and accessible \cite{floridi2018ai4people, mittelstadt2016ethics, ashoori2019ai, bernard2025systematic}. Approaches to increase transparency range from generating system explanations \cite{eslami2019user, kizilcec2016much, balagopalan2022road} to policy frameworks \cite{lima2022conflict, wagner2020regulating} to documentation methods \cite{mitchell2019model, pushkarna2022data}. Techniques for explainability represent a significant proportion of this literature, particularly as it relates to Machine Learning (ML) and AI (often called XAI; e.g., \cite{dwivedi2023explainable}). Transparency and explainability have been shown to be important factors influencing trust in information systems \cite{knowles2015models} and more specifically AI \cite{stephanidis2019seven, rawal2021recent}.


Although increasing transparency in information systems is generally viewed positively, it can have unintended consequences \cite{corbett2023interrogating}. Explanations can promote the adoption of correct AI advice \cite{horne2019rating, epstein2022explanations}, but may also encourage overreliance on incorrect outputs \cite{bansal2021does, buccinca2020proxy, jacobs2021machine}. Indeed, explanations can increase confidence in AI recommendations without improving, and sometimes worsening, decision quality \cite{buccinca2021trust, cetinkaya2025between}. Other studies, however, find no effect of transparency features on trust \cite{ribes2021trust, kaplan2023trust}. Our study builds on this literature by examining how users perceive transparency, trustworthiness, and AI advice adoption.

Unlike traditional XAI explanations, which often focus on system logic, conversational LLM explanations are more about the data sources underlying their outputs. Hence, one method to increase the transparency of LLMs is to make the the data sources used in AI-generated responses visible and accessible to users through citations. Subsequently, displaying citations may increase users' trust in the AI, as suggested by \citet{ding2025citations}. Like \citet{ding2025citations}, Study 1 manipulates citation presence. However, we extend this work in two ways. First, we examine political news fact-checking, where information trust is strongly influenced by prior beliefs and motivated reasoning, unlike in generic question answering tasks (discussed in more detail in Section \ref{sec:misinfo}). Second, Study 2 manipulates the political \textit{distribution} of citations rather than their \textit{validity}.


\subsubsection{Fairness as an Antecedent of Trust in AI}
Another critical indicator of trust in AI is users' perceived \textit{fairness} of the system, which may be assessed through transparency features like citations. Fairness captures users' perceptions of whether the system produces unbiased and equitable outputs \cite{hardt2016equality, bernard2025systematic}. Just as with the concept of transparency, there are many perspectives, contexts, and operationalizations of fairness across the academic literature. However, broadly speaking, it has been shown that people are more likely to accept outcomes if the process is perceived as neutral, consistent, and fair \cite{tyler2000social, shin2025human}. What factors determine fairness perceptions are, however, very context-specific. 

The context of our study is fact-checking political news articles. Fairness in this context is ``achieved when all involved parties’ perspectives are represented, and no more favorable treatment of any side – either qualitatively or quantitatively – exists'' \cite{lee2005liberal, eddy2026exploring}. While news consumers interpret fairness in different ways, and these perceptions are informed by prior perceptions of journalism more broadly \cite{mont2023fair}, surveys suggest that most people prefer ``impartial'' news, and that perceived fairness is a primary reason for trusting or distrusting news \cite{ardevol2017effects, newman2017bias, fletcher2021many, mont2023fair}. Given that our system context mimics that of the news context (i.e., narratives with underlying sources), we conceptualize perceived fairness of the chatbot in this way.

Specifically, in our experimental setting, there are two intertwined ways users may assess the fairness of the fact-checking chatbot. First, users may assess the fairness of the narrative produced by the chatbot, in the same way that news consumers judge the fairness of individual news coverage (i.e., does the narrative present competing political perspectives in a balanced and impartial way?). Second, when source citations are shown, the user may assess the balance of news sources cited, which in and of themselves embed partisan cues (discussed in more detail in Section \ref{sec:sourcecues}). These two paths to assess fairness are intertwined due to how conversational LLMs generate text: the narrative presented by the chatbot is not independent of the sources it draws upon. Rather, the selection, distribution, and framing of information from cited sources determine the resulting narrative. In Study 1 of this paper, we manipulate the presence of citations. When citations are not present, users' ability to assess fairness is limited to assessing the fairness of the narrative. When citations are present, both paths of assessment are available. In Study 2 of this paper, we manipulate the distribution of sources used and cited by the chatbot, thereby changing both the narrative and source cited together. While a granular controlled study could artificially separate the generated narratives from the underlying sources, the goal of this paper is to examine the impact of source citations by LLM chatbots in the most realistic setting possible. Hence, we chose ecologically validity over more granular control.

\subsection{News Source Cues and Heuristics}\label{sec:sourcecues}

People rely on various cognitive heuristics when evaluating news, including perceived social consensus, writing style, narrative coherence, and alignment with prior knowledge or beliefs \cite{metzger2010social, lewandowsky2012misinformation, go2014effects}. One prominent heuristic is source trustworthiness, as people are more likely to trust and engage with information from sources that they perceive as trustworthy \cite{metzger2007making, metzger2010social, go2014effects, tang2026examining}. In political news, source credibility perceptions vary across partisan groups \cite{stroud2013perceptions, landreville2019and, hmielowski2022talking, VarierHorne2025}. Although some studies find limited downstream effects of partisan source cues \cite{blum2024partisan, grossmann2018partisan}, research consistently demonstrates the influence of source incongruity in U.S. politics \cite{reid2012self, lin2016role, yun2018hostile, cloudy2022ai, craig2024role, shearer2025political}. As put by \citet{lenz2025effects} in the context of citations by LLMs: ``Since citations increase trust by providing social proof, their effect could be nullified if the user does not value that source''. Hence, given our study context, source citation incongruity (or congruity) likely plays some role in one's perceptions about the fairness of generated information and subsequently their adherence to generated advice.


\subsection{Psychology of Misinformation and Misinformation Interventions} \label{sec:misinfo}

\subsubsection{Susceptibility to Misinformation}
Prior research identifies several factors that explain individual's susceptibility to misinformation. While there are multiple points of contention within the literature, there are also many points of consensus \cite{pennycook2026consensus}. Many studies have found evidence that belief in misinformation is influenced by basic cognitive processes such as information fluency/familiarity \cite{pennycook2018prior, pillai2021effects} and a lack of analytical thinking \cite{pennycook2019lazy, ross2021beyond}. Many studies have also found evidence that belief in misinformation is influenced by motivational factors such as confirmation bias \cite{nickerson1998confirmation} and political ideology \cite{vegetti2020impact}.

Perhaps most important to our study is the role of political ideology. As put by \citet{pennycook2026consensus}, ``[p]olitical ideology consistently predicts increased belief in politically congruent misinformation.''. Political ideology impacts information consumption and trust more broadly, not only for misinformation. As noted by \citet{pennycook2026consensus}, political leaning is also associated with believing in politically congruent \textit{true} information. For example, \citet{pereira2023identity} found that ``Democrats and Republicans were both more likely to believe news about the value-upholding behavior of their ingroup or the value-undermining behavior of their outgroup'' for both true and false information. Hence, partisanship's role in misinformation susceptibility likely reflects its broader role in information trust and belief, no matter the information's ground truth.


These prior results are important for the present paper for multiple reasons. First, the stimuli used in this study are true and false political news headlines. As the above mentioned literature suggests, one's trust in political news headlines, no matter the ground truth, should be impacted by one's political leaning. To control for baseline differences in headline trust across political leaning, we measure participants' political congruency with each headline via crowd-sourced headline leaning data (describe in detail in Section \ref{sec:headline} and in the supplement). Second, political ideology may not only play a role in one's trust in specific information but also the sources of that information. To better understand how political ideology may impact the effect of source citations in conversational LLM outputs, we follow up our study that manipulates the presentation of source citations with a second study that manipulates the political distribution of source citations.

\subsubsection{Misinformation Interventions}
Misinformation interventions commonly include content labels, accuracy prompts, and inoculations \cite{kozyreva2024toolbox}. Content labels can reduce trust in and perceived accuracy of false information, as well as sharing intentions \cite{walter2020fact, yaqub2020effects, martel2023misinformation, horne2025does}, but may face scalability challenges \cite{morrow2022emerging, horne2023ethical}. More scalable alternatives include accuracy prompts, which redirect attention toward accuracy \cite{pennycook2021shifting}, and inoculations, which build resistance to manipulation by exposing individuals to weakened examples of misinformation techniques \cite{roozenbeek2022psychological}. However, both approaches face limitations in effect size and durability \cite{wang2025limited, pennycook2026consensus}. Overall, these interventions can mitigate misinformation, although their effects are often modest.

Very little research has been done on the use of conversational chatbots in fact-checking interventions, the intervention examined in this paper. However, theoretically, fact-checking using conversational chatbots may reduce some of the limitations of prior studied interventions, such as scalability. Studies so far suggest that the effectiveness of LLM-based fact-checking is mixed. For instance, prior work demonstrated that fact-checking information from ChatGPT does ``not necessarily enhance users’ abilities to discern headline accuracy or promote accurate news sharing'' \cite{deverna_fact-checking_2024}. Although this work was limited by its use of static stimuli rather than allowing participants to dynamically prompt the LLM. In more recent work that used a system that mirrored real-world LLMs for fact-checking, fact-checking information was found to be effective at shifting trust in both true and false news headlines \cite{he2026effectiveness}. Furthermore, other works suggest that LLMs are persuasive in related tasks, such as decreasing (or increasing) conspiracy beliefs \cite{costello2024durably, costello2026large} and reducing science skepticism \cite{hornsey2025using}, due to their ability to provide evidence-based counterarguments \cite{boissin2025dialogues}. Our study uses a system that reflects real-world conversational LLM usage and supports natural user interactions, more closely aligning with the latter studies. We examine how our results are similar and different from these latter studies in the Discussion section of this paper.

\subsubsection{Outcome Measurements in Misinformation Intervention Studies}
Research on misinformation interventions and misinformation susceptibility commonly focus on three outcome variables which are used to evaluate intervention \textit{effectiveness}. First, \textit{sharing intention} refers to individuals’ willingness or likelihood of sharing information with others on social media \cite{mena2020cleaning, yaqub2020effects, epstein2022explanations, koch2023effects, lu2023psychological, deverna_fact-checking_2024}. Second, \textit{accuracy perception} refers to individuals’ judgments about the accuracy of information, reflecting their ability to distinguish between true and false content \cite{pennycook2020fighting, pennycook2020implied, lu2023psychological, deverna_fact-checking_2024}. Some studies that measure sharing intentions or accuracy perceptions create measures of \textit{discernment} by taking the difference in sharing/perception of true information relative to false information (e.g., \cite{epstein2022explanations, deverna_fact-checking_2024}). Third, closely related to accuracy perceptions is the \textit{perceived trustworthiness} of information, which refers to the degree to which individuals perceive information as credible, reliable, and worthy of belief \cite{roozenbeek2022psychological, brodsky2021improving, armand2023social, horne2025does, horne2025people, horne2026evaluating}. Some studies use the terms belief and trust interchangeability. However, no matter the specific term used, most of these studies evaluate changes in trust/belief in false content relative to control (sometimes called \textit{trust calibration} or \textit{belief calibration}) \cite{kozyreva2024toolbox}.


While related, these outcome measures are psychologically distinct and not always correlated \cite{pennycook2026consensus}. For example, older adults may be more likely to share misinformation despite being less likely to believe it \cite{lazer2021covid}, although other studies find a positive correlation between belief and sharing intentions \cite{pereira2023identity}. Moreover, asking about one outcome before another can introduce priming effects \cite{pennycook2021shifting, lin2024reducing, pennycook2026consensus}. To avoid these effects, we focus on a single measure of intervention effectiveness, corresponding to the third outcome above: perceived trustworthiness of information.
An effective intervention decreases trust in false news headlines and increases trust in true news headlines relative to a control condition, consistent with prior work on trust calibration.


\section{Method}
We conducted two between-subjects studies to examine the presentation of citations in LLM generated fact-checking information. The two studies shared the same conversational fact-checking system, headline pool, outcome measures, and analytic approach. We describe this shared apparatus here. Figure~\ref{fig:procedure} summarizes the trial flow in both studies, and details about study-specific conditions, samples, and results follow in the subsequent sections.

\subsection{Interface Design}

\begin{figure}[ht]
  \centering
  \includegraphics[width=0.90\linewidth]{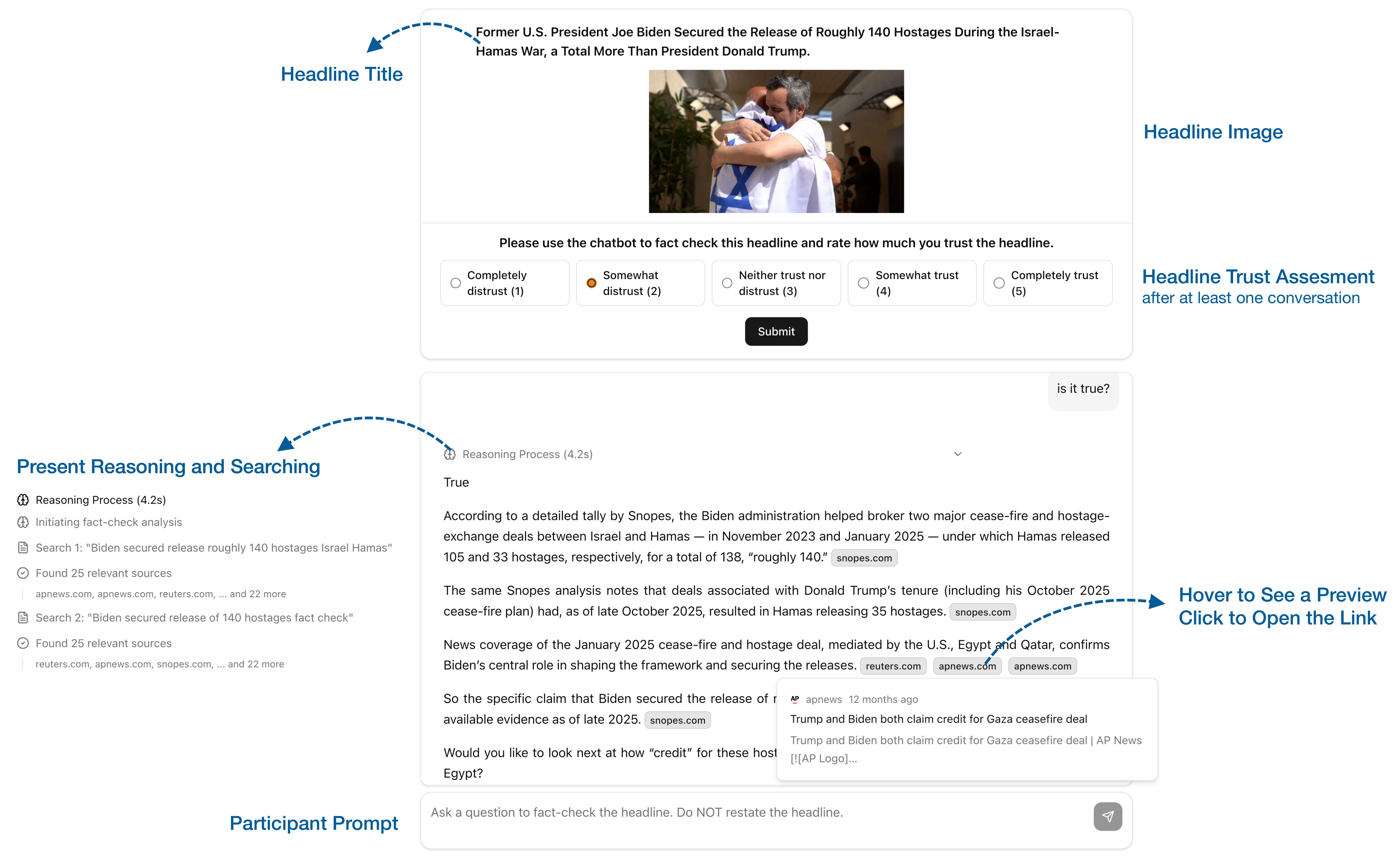}
  \caption{The AI fact-checking interface in the \textsc{Citation} condition, including the persistent headline card, trust rating, conversational transcript, and citation hover card.}
  \Description{Screenshot of the Citation-condition interface. At the top, a headline card shows the title Former U.S. President Joe Biden Secured the Release of Roughly 140 Hostages During the Israel-Hamas War, a Total More Than President Donald Trump, with a photograph of two people embracing. Below it is a 5-point trust scale from Completely distrust (1) to Completely trust (5), with Somewhat distrust (2) selected, and a Submit button. The chat panel shows the prompt is it true? and a chatbot reply that begins with the verdict True, followed by an explanation with citation badges for snopes.com, apnews.com, reuters.com, and ijr.com. A hover card previews a Snopes article. The left side shows the reasoning process, including fact-check searches and found sources. The input field reads Ask a question to fact-check the headline. Do NOT restate the headline.}
  \label{fig:interface}
\end{figure}

The fact-checking chatbot was a web-based conversational system designed to facilitate interactive fact-checking.
As shown in Figure~\ref{fig:interface}, the interface featured a vertical split-layout.
The top section contained a fixed headline card that persistently displayed the news headline and its associated image.
The user's headline trust assessment was displayed below the headline.
The headline trust assessment UI was disabled until one round of conversation was completed. A round was one prompt from the participant and the chatbot's reply to it. There was no upper limit: participants could keep asking follow-up questions until they submitted their rating, which cleared the conversation and moved on to the next headline. Across both studies, participants completed $M = 1.20$ rounds per headline ($SD = 0.64$, median $= 1$, range $1$--$18$), and $84.8\%$ of headlines ended after the single required round (Tables~\ref{tab:behavior_study1} and \ref{tab:behavior_study2} break this down by condition).

Below the headline card was the fact-checking chatbot.
Users could ask questions about the claim and the chatbot's responses were generated with reasoning and web search results.
The input field read ``Ask a question to fact-check the headline. Do NOT restate the headline.'' The interface added the headline to the participant's first prompt as context, and the task instructions told participants that the chatbot already knew which headline they were checking. We asked participants not to restate it so that they would use their prompts to ask about the claim rather than to retype or rephrase the headline. This setup also resembles chatbots built into social media platforms, where users ask about a post they are viewing and the platform passes the post to the model as context.

When in-text citations were present, we implemented a hover card interaction so that participants could evaluate sources without disrupting the reading flow.
Participants could hover over a citation badge that displayed the domain name to reveal a card displaying detailed source information, including the source's title, domain name, a text snippet, and the publication date.
Participants could click on the citation badge to open the link to the source.
Figure~\ref{fig:interface} shows the interface when in-text citations were present.

\subsection{AI Agent}\label{sec:agent}
The backend of the fact-checking interface was powered by a Large Language Model (GPT-5.1).
We configured the model with \textit{medium} reasoning effort and set the service tier to \textit{priority} to ensure high-quality and low-latency responses.
To ensure up-to-date and factually grounded responses, the model was equipped with a \texttt{web\_search} tool (powered by Exa), allowing it to retrieve real-time information from the internet.
The search tool was configured to return up to 25 results, prioritizing content published after January 1, 2025.
It used a \textit{fast} search type and retrieved up to 1500 characters of text per result.
Since both our studies were conducted with participants in the United States using U.S. news, the user location was set to ``US'' to ensure relevant regional context.

The agent's behavior was further controlled via a system prompt.
The prompt instructed the model to: (1) start with a clear ``True'' or ``False'' verdict, (2) keep responses concise (under 180 words), and (3) strictly cite only the sources retrieved by the search tool.
The third instruction was conditional on the experimental condition: in the conditions that presented sources it required the model to cite only URLs the search tool had actually returned, in a fixed format (see System Prompt in the supplement), whereas in \textsc{No Citation} it directed the model not to disclose the sources it had used. The fixed format let the interface detect each citation in the reply and display it as the badge and hover card shown in Figure~\ref{fig:interface}.
The retrieval configuration itself never varied, so the evidence available to the agent was the same either way.
The verdict requirement applied to the chatbot's first reply for every headline, whatever the participant had typed. Later replies answered follow-up questions without repeating the verdict. Fixing the verdict's position meant that every participant in a chatbot condition received a verdict at the same point in the exchange, which the analysis by verdict correctness requires (Section~\ref{sec:analytic}). The model followed the instruction in 99.8\% of first replies.

\subsection{Headline Dataset}
\label{sec:headline}
We constructed a pool of 200 recent political headlines (half true, half false), following \citet{horne2025does}. False headlines were sourced from fact-checking organizations, while true headlines came from both fact-checks and reputable news outlets. In a pre-test, 356 participants rated each headline's political leaning on a 5-point scale from 1 (very unfavorable to Democrats) to 5 (very favorable to Democrats), following \citet{chen2023makes}. After excluding 43 politically neutral headlines, we randomly selected 33 headlines from each of four categories (true-left, true-right, false-left, and false-right), yielding 130 balanced stimuli. A separate pre-test collected 4,552 unassisted trust ratings from politically representative participants (M = 35 ratings per headline), providing a measure of headline difficulty for use as a control in the main experiments.  The final set of 130 headlines along with details about this process are provided in the supplement (Headline Dataset)

\subsection{Procedure and Measures}
\begin{figure}[ht]
  \centering
  \includegraphics[width=\linewidth]{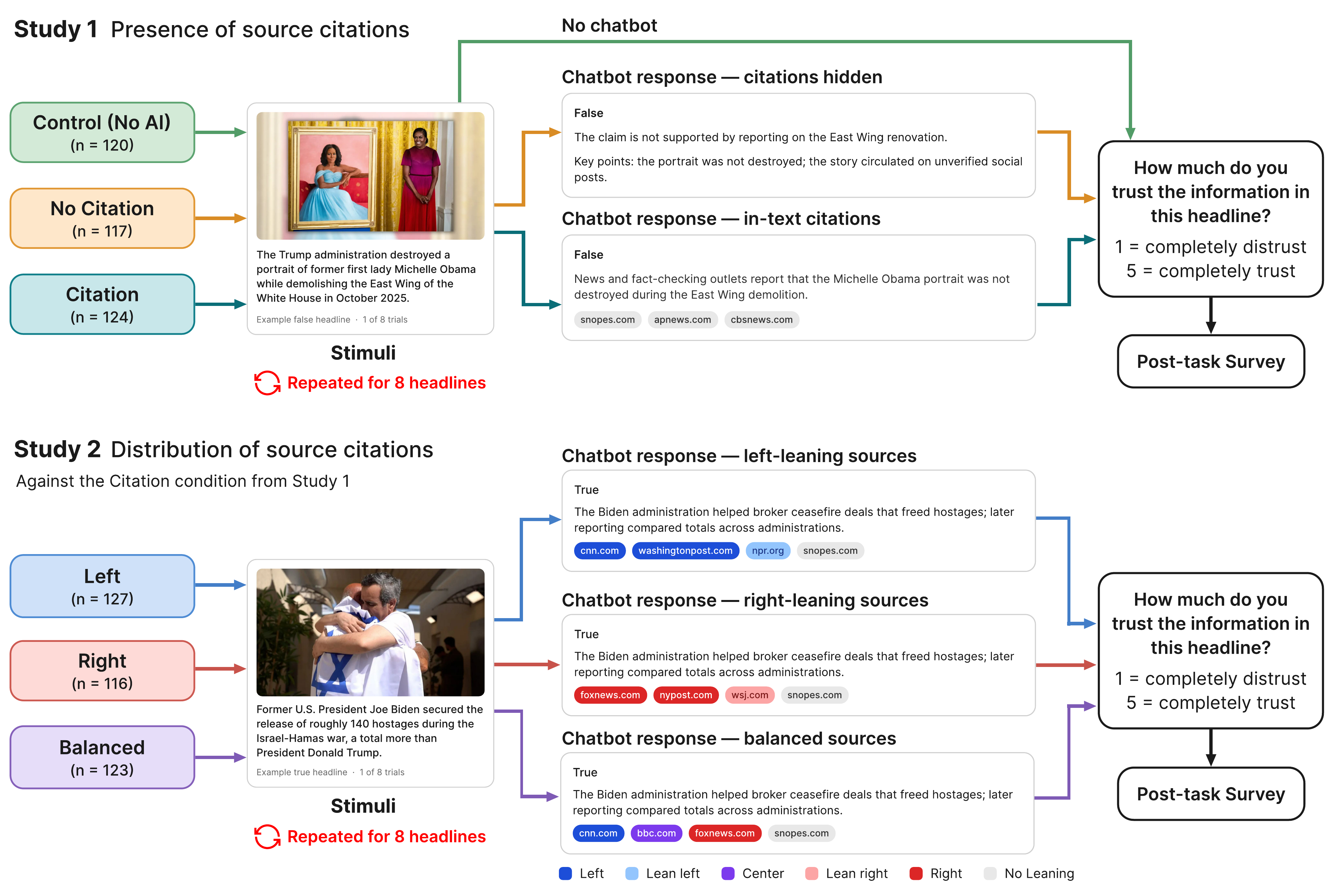}
  \caption{Experimental procedure for Study~1 (top) and Study~2 (bottom).
  In each of eight trials, participants viewed a political headline.
  Except in the Study~1 \textsc{Control} condition, they then received a chatbot response whose source citations were manipulated by condition, and rated trust in the headline on a 5-point scale from completely distrust to completely trust.}
  \Description{Two-panel flowchart of the experimental procedure. In Study 1, participants are assigned to Control (No AI, n=120), No Citation (n=117), or Citation (n=124). Control participants view a headline and rate trust from 1, completely distrust, to 5, completely trust. Chatbot participants view the same headline, receive a False verdict either with citations hidden or with in-text citation badges, then rate trust. The trial repeats for 8 headlines and ends with a post-task survey. In Study 2, participants are assigned to Left (n=127), Right (n=116), or Balanced (n=123), compared against the Study 1 Citation condition. Each group sees a True verdict with color-coded source badges: blue for left-leaning outlets, red for right-leaning outlets, purple for center, and gray for fact-checkers with no leaning. Participants then rate trust, repeat the trial for 8 headlines, and complete the post-task survey.}
  \label{fig:procedure}
\end{figure}

Participants rated their trust in eight true and false political news headlines randomly selected from the constructed headline pool, as shown in Figure~\ref{fig:procedure}. Half of these headlines were true and half were false. For each headline, participants indicated how much they trusted the information on a 5-point scale (\textit{completely distrust} to \textit{completely trust}). We chose to measure headline trust as a uni-dimensional metric to match the single trust measures used in prior fact-checking works (e.g., \cite{horne2025does, horne2026evaluating, he2026effectiveness}), but we recognize that trust and distrust can be measured as distinct concepts.


Except in the no-AI control condition in Study~1, the headline trust rating became available only after one conversational round with the chatbot. After the eight-headline task, participants in the AI conditions completed a post-survey assessing perceived transparency, fairness, and trust in the chatbot, each with three items on a 7-point Likert scale adapted from \citet{shin2021effects} and presented in the same order (transparency, fairness, trust), along with covariates such as political orientation, media trust, and attitudes toward AI (see Survey Instruments in the supplement).

\subsection{Analytic Approach}
\label{sec:analytic}
Our analysis addressed two outcomes: \textit{headline trust calibration}, recorded \textit{per trial}, and the \textit{chatbot perception composites} (perceived transparency, fairness, and trust in the chatbot), recorded once \textit{per participant}. 
Trials were clustered within participants and headlines because each participant rated eight headlines drawn from a shared pool. We accordingly fitted linear mixed models with crossed random intercepts for participant and headline. Changes in headline trust compared to control represent the intervention effectiveness.
The perception composites had no grouping structure and were fit by ordinary least-squares. The mixed models were estimated by maximum likelihood. Coefficients were tested with Wald tests and reported with 95\% confidence intervals.

Two features of the setting kept trial-level headline trust ratings from being pooled into a single model. First, AI's wrong verdicts could confound the effect of the interface on the rating.
Second, accepting a true headline and rejecting a false one are not mirror images, since the two demand different reasoning and, more importantly, are pulled in opposite directions by political congruence.
We therefore cross headline veracity with verdict correctness and estimate the model separately within each resulting subset: (a) a correct AI verdict on a true headline, (b) a correct AI verdict on a false headline, and (c) a true headline incorrectly judged false by the AI. Within each subset, participants in every condition received the same verdict, so differences in chatbot accuracy between conditions do not enter the condition contrasts.
The fourth cell, false headlines the chatbot endorsed, was too sparse to model.
\textsc{Control} trials carried no AI verdicts and were assigned to subsets by the true and false headlines: every true Control trial is the unassisted baseline in (a) and (c), and every false Control trial is the unassisted baseline in (b). The models used the variables listed below.

\paragraph{Headline trust calibration (DV, per trial)} Trust in the headline on a 5-point scale, reverse-coded for false headlines ($6-x$) so that higher values denote trust better matched to the headline's veracity. Because each subset is modeled separately, the reversal only aligns the sign of coefficients in (b); low trust is not treated as a distinct measure of distrust.
\paragraph{Perceived transparency, fairness, and trust of the chatbot (DV, per participant)} Mean of three 7-point items each ($\alpha = 0.87$, $0.88$, $0.97$), rank inverse-normal transformed before fitting. The composites were strongly left-skewed (skewness $-1.1$ to $-1.5$; 12--18\% of participants at the ceiling of 7), and residuals on the raw scale were non-normal (Shapiro--Wilk $W \le 0.94$, $p < 0.001$). 
\paragraph{Condition (IV)} Between-subjects factor (conditions defined in Sections~\ref{sec:study1_design} and~\ref{sec:study2_design}), dummy-coded against a reference condition: \textsc{Control} for headline trust calibration and \textsc{No Citation} for perceptions in Study~1, and \textsc{Citation} in all Study~2 models, including the source-congruence recode.
\paragraph{Political spectrum, PS (moderator, per participant)} Self-reported orientation from 1 (very liberal) to 7 (very conservative).
\paragraph{Headline congruence, HS (moderator, per trial)} Alignment between a headline's politics and the participant's own, $7-|l_h-\mathrm{PS}|$, where $l_h = 8.5 - 1.5\,r_h$ places the headline's mean pre-test rating $r_h$ (Section~\ref{sec:headline}) on the participant's scale: it reverses the direction and rescales 1--5 to 7--1, so a headline very unfavorable to Democrats ($r_h=1$) maps to very conservative ($l_h=7$) and one very favorable to Democrats ($r_h=5$) to very liberal ($l_h=1$); $7$ denotes perfect alignment. 
\paragraph{Source congruence (Study~2 only, per participant)} Whether the cited sources leaned the same way as the participant. In \textsc{Left} and \textsc{Right}, participants on the sources' side are \textsc{Congruent} (e.g., a liberal, PS 1--3, in \textsc{Left}), those on the other side are \textsc{Incongruent}, and those at the midpoint (4) are \textsc{Moderate}. \textsc{Balanced} is not recoded. Because PS is measured rather than assigned, source congruence is not randomized (Section~\ref{sec:study2_design}).
\paragraph{Controls} All models controlled for participants' age and sex. The per-trial models also controlled for each headline's length (character count) and difficulty, and the per-participant models also controlled for the number of incorrect verdicts the participant received from the chatbot across the eight trials. Headline difficulty is the reverse of each headline's mean correctness on the unassisted trust pre-test (see Section~\ref{sec:headline}), coded like the trial-level outcome ($6-x$ for false headlines), so higher values mark harder headlines in every subset; a negative coefficient therefore means harder headlines received less calibrated trust. Age, headline length, and headline difficulty are standardized within each model.

The trial-level models additionally carried the interactions of condition with HS and, in Study~1, with PS, since an interface may operate differently depending on the participant and the headline. We refit both effectiveness models, adding the controls one set at a time to a model with none. The reported condition contrasts are stable across these specifications (see Robustness of Effectiveness Models to Alternative Controls in the supplement).

\section{Study 1: AI Assistance and Citation Presentation}
In Study 1, our goal was to examine the impact of \textit{using} an LLM chatbot to fact-check and of the \textit{presence} of source citations within its fact-checking information.
Specifically, we compared fact-checking effectiveness with and without the chatbot. Among participants who used the chatbot, we also examined how displaying its source citations affected their perceptions of the chatbot's transparency, fairness, and trustworthiness, as well as fact-checking effectiveness. The agent searched the web with the same configuration in both chatbot conditions (Section~\ref{sec:agent}), so the citation contrast varied whether the sources were shown, not whether they were used

\subsection{Design}\label{sec:study1_design}
Study 1 used a between-subjects design with three conditions that varied whether participants could use the AI system and whether the chatbot displayed source citations (see Figure~\ref{fig:procedure}):

\begin{itemize}
    \item \textbf{\textsc{Control} (No AI)}: Participants rated their trust in eight randomly selected headlines without using the conversational AI system to fact-check the headlines. The interface is consistent with Figure~\ref{fig:interface}, but without the chatbot.
  \item \textbf{\textsc{No Citation}}: The chatbot interface did not display any source citations. 
  \item \textbf{\textsc{Citation}}: The chatbot interface displayed in-text source citations.
\end{itemize}

\subsection{Participants}
We recruited participants via Prolific using a politically representative sampling strategy. The sample was stratified by political affiliation, age, and sex to ensure demographic diversity in the United States. Stratification targets for age and sex were based on standard representative sample proportions, while political affiliation targets were derived from 2023 Statista data. This study was deployed in two batches, one in December 2025 and another round in March 2026. Participants in the AI-assisted conditions were randomly assigned to \textsc{No Citation} ($n=117$) or \textsc{Citation} ($n=124$).
\textsc{Control} participants ($n=120$) were recruited separately from the other conditions, with the same recruitment strategy, headlines, and trust scale; none of them took part in any other condition. The resulting sample of $N=361$ had a mean age of $47.02$ years ($SD=16.27$). Sex came from participants' Prolific profiles, which record it only as female or male, so other gender identities were not captured: $176$ participants were female, $184$ were male, and $1$ had no available record.
Mean political orientation was $3.77$ ($SD=1.93$) on a 7-point scale from very liberal to very conservative ($44.6\%$ liberal at 1--3, $19.4\%$ moderate at 4, $36.0\%$ conservative at 5--7).
Demographics by condition are reported in the supplement (Participant Demographics). 

\subsection{Results}

\subsubsection{Chatbot Accuracy During Study 1}
To properly contextualize our results, we first report how often the chatbot provided a correct verdict about the headline to study participants. In Study 1, the chatbot was correct on 64.2\% of true headlines and 98.6\% of false ones. Participants in the two chatbot conditions ($n=243$; \textsc{Control} participants saw no verdicts) received a mean of 1.5 incorrect AI verdicts across eight headlines ($SD=1.17$, median=1, range 0--4), and 23.9\% received none. Further details about the chatbot's performance can be found in the supplement (LLM Performance).


\subsubsection{Participant Behavior During Study 1}
Table~\ref{tab:behavior_study1} summarizes how participants used the chatbot. Most conversations ended after the single round required to unlock the rating. In \textsc{Citation}, most participants hovered over a citation badge at least once, but they rarely lingered (median hover $0.04$ seconds) or clicked through to a source. Participants in \textsc{No Citation} sent slightly more prompts than those in \textsc{Citation} ($p=0.046$) and asked a follow-up on more of their trials ($19.0\%$ vs.\ $12.8\%$, $p=0.041$).


\begin{table}[ht]
  \centering
  \caption{Participant behavior by condition in Study 1. Time runs from headline onset to the trust rating. Follow-up trials had more than one prompt (the rating unlocked after one). The last three columns give the share of participants who did each at least once; only badge clicks were logged, so the click column is a lower bound. $^{*}$Differs from \textsc{Citation}, $p<0.05$ (Mann--Whitney $U$ tests on participant means). The badge columns have no comparison because \textsc{No Citation} displayed no citations.}
  \label{tab:behavior_study1}
  \small
  \begin{tabular}{l c c c c c c c}
    \toprule
    & \multicolumn{2}{c}{Time per headline (s)} & Prompts per & Trials with & Hovered & Hovered & Clicked \\
    \cmidrule(lr){2-3}
    Condition & Mdn & $M$ & headline, $M$ & follow-up (\%) & a badge (\%) & $\geq$1 s (\%) & a source (\%) \\
    \midrule
    \textsc{No Citation} & 59.2 & 77.2 & 1.24$^{*}$ & 19.0$^{*}$ & -- & -- & -- \\
    \textsc{Citation}    & 53.4 & 76.5 & 1.17 & 12.8 & 72.8 & 8.0 & 4.0 \\
    \bottomrule
  \end{tabular}
\end{table}

\begin{figure}[ht]
  \centering
  \includegraphics[width=0.6\linewidth]{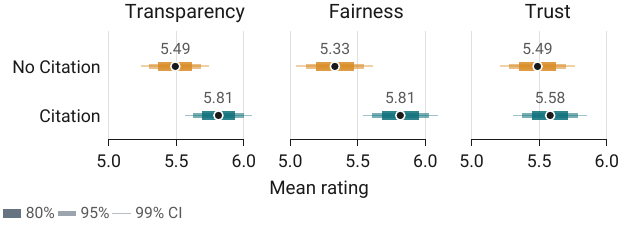}
  \caption{Perceived transparency, fairness, and trust of chatbot by condition in Study 1 (\textsc{No Citation} vs.\ \textsc{Citation}). Points are group means labeled with their value; the nested bars show 80\%, 95\%, and 99\% confidence intervals, thick to thin. The panels are descriptive, showing where each condition falls on the 1--7 scale; the significance tests for these contrasts are reported in Table~\ref{tab:study1_perceptions}.}
  \Description{Three forest-style panels of mean ratings on a 5.0 to 6.0 scale for Transparency, Fairness, and Trust, comparing No Citation and Citation. Nested bars show 80, 95, and 99 percent confidence intervals. Transparency means are 5.49 for No Citation and 5.81 for Citation. Fairness means are 5.33 for No Citation and 5.81 for Citation. Trust means are 5.49 for No Citation and 5.58 for Citation.}
  \label{fig:rq1_study1}
\end{figure}

\subsubsection{Perceptions of the Chatbot's Transparency, Fairness, and Trustworthiness}

Figure \ref{fig:rq1_study1} shows the distribution of perceptions within each condition. Table~\ref{tab:study1_perceptions} tests these differences using three regressions that hold participants' demographics, their political leaning, and the number of incorrect verdicts they received from the chatbot. When the chatbot cited sources, participants perceived transparency ($\beta = 0.258$, $p = 0.037$) and perceived fairness increased ($\beta = 0.379$, $p = 0.002$) but not their trust in the chatbot ($\beta = 0.066$, $p = 0.591$). Although the agent searched the web live and its results could vary across participants and deployment rounds, both groups used the same search configuration and were randomly assigned within each round, so these gains reflect the visibility of the evidence rather than any systematic difference in the evidence itself. Citing sources therefore made the chatbot seem more transparent and fair even without making participants trust it more.  A parallel mediation model decomposes this null effect (see Transparency and Fairness as Mediators of Trust in the Chatbot in the supplement).
The indirect effects of citations on trust were positive through fairness ($0.236$, 95\% CI $[0.087, 0.395]$) and transparency ($0.060$, $[0.003, 0.134]$), and the direct effect was negative ($-0.219$, $[-0.371, -0.066]$).
These opposite-signed paths form a suppression pattern, in which the total effect remained null ($0.078$, $[-0.162, 0.317]$).

Neither participants' position on the political spectrum nor the number of incorrect verdicts they encountered predicted any of the three perceptions. Descriptively, trust in the chatbot varied little with political orientation: liberal, moderate, and conservative participants were at most $0.48$ points apart in both \textsc{No Citation} and \textsc{Citation} (see Trust by Political Orientation in the supplement).

\begin{table}[ht]
  \centering
  \caption{Linear Model Results for Perceptions of the Chatbot in Study 1. Because the composites are strongly left-skewed with a substantial ceiling, each outcome is rank inverse-normal transformed; coefficients are therefore in standard deviations of the normalized outcome. The \textsc{Control} condition is absent because it had no chatbot to evaluate. Note, the coefficients are in standard deviations of the rank-normalized outcome and correspond to gains of $0.31$ and $0.47$ scale points.}
  \label{tab:study1_perceptions}
  \small
  \setlength{\tabcolsep}{2.5pt}
  \begin{tabular}{l r c c r c c r c c}
    \toprule
    & \multicolumn{3}{c}{(a) Transparency} & \multicolumn{3}{c}{(b) Fairness} & \multicolumn{3}{c}{(c) Trust} \\
    \cmidrule(lr){2-4} \cmidrule(lr){5-7} \cmidrule(lr){8-10}
    Predictors & \multicolumn{1}{c}{Estimate} & \multicolumn{1}{c}{95\% CI} & \multicolumn{1}{c}{$p$} & \multicolumn{1}{c}{Estimate} & \multicolumn{1}{c}{95\% CI} & \multicolumn{1}{c}{$p$} & \multicolumn{1}{c}{Estimate} & \multicolumn{1}{c}{95\% CI} & \multicolumn{1}{c}{$p$} \\
    \midrule
    (Intercept) & -0.119 & [-0.373, 0.135] & 0.361 & -0.209 & [-0.461, 0.043] & 0.105 & -0.108 & [-0.361, 0.146] & 0.406 \\
    \addlinespace
    \multicolumn{10}{l}{\textit{Main Effects}} \\
    \textsc{Citation} (vs.\ \textsc{No Citation}) & 0.258 & [0.016, 0.499] & \textbf{0.037} & 0.379 & [0.140, 0.618] & \textbf{0.002} & 0.066 & [-0.175, 0.307] & 0.591 \\
    Political Spectrum (PS) & -0.000 & [-0.061, 0.061] & 0.999 & -0.045 & [-0.106, 0.016] & 0.151 & -0.041 & [-0.102, 0.020] & 0.192 \\
    \addlinespace
    \multicolumn{10}{l}{\textit{Control Variables}} \\
    Age & -0.014 & [-0.134, 0.107] & 0.826 & -0.005 & [-0.125, 0.115] & 0.936 & 0.004 & [-0.117, 0.125] & 0.949 \\
    Sex (Male) & 0.142 & [-0.098, 0.382] & 0.247 & 0.042 & [-0.196, 0.280] & 0.731 & 0.161 & [-0.079, 0.400] & 0.190 \\
    AI Incorrect Verdicts & -0.064 & [-0.165, 0.038] & 0.220 & -0.015 & [-0.116, 0.086] & 0.769 & -0.013 & [-0.114, 0.089] & 0.805 \\
    \bottomrule
  \end{tabular}
\end{table}

\subsubsection{Intervention Effectiveness}
In Table \ref{tab:study1_effectiveness}, we show the results of linear mixed-effects models for (a) trust in true headlines (accepting truths), (b) low trust in false headlines (rejecting falsehoods), and (c) trust in true headlines that the chatbot wrongly labeled false (resisting incorrect verdicts). In columns (a) and (b), a higher value means the participant followed a correct verdict, whereas in column (c) it means the participant withstood an incorrect verdict. Hence, a higher value refers to a more accurate judgment by the participant throughout.

\begin{table}[ht]
  \centering
  \caption{Linear Mixed Model Results for Intervention Effectiveness in Study 1, with \textsc{Control} as the reference so that each chatbot row reports the gain over unassisted judgment. Headline Congruence (7 = participant and headline at the same position) and political spectrum are centered at the scale midpoint (4), so each condition coefficient is that condition's effect for a moderate participant reading a headline neither congruent nor incongruent with them. Columns (a) and (b) cover trials on which the chatbot returned the correct verdict; column (c) covers true headlines the chatbot wrongly called false, where a higher rating means the participant kept trusting the headline and thus resisted the mistaken verdict. \textsc{Control} has no verdict, so it contributes every true trial to (a) and (c) and every false trial to (b). Because both chatbot rows share this baseline, the direct \textsc{Citation}-versus-\textsc{No Citation} comparison is the difference between them; the supplement report the identical fit re-referenced to \textsc{No Citation}, where that comparison appears as a single row with its own interval and $p$-value.}
  \label{tab:study1_effectiveness}
  \footnotesize
  \setlength{\tabcolsep}{2.5pt}
  \begin{tabular}{l r c c r c c r c c}
    \toprule
    & \multicolumn{3}{c}{(a) Accepting Truths ($n=1101$)} & \multicolumn{3}{c}{(b) Rejecting Falsehoods ($n=1438$)} & \multicolumn{3}{c}{(c) Resisting Incorrect Verdicts ($n=827$)} \\
    \cmidrule(lr){2-4} \cmidrule(lr){5-7} \cmidrule(lr){8-10}
    Predictors & \multicolumn{1}{c}{Estimate} & \multicolumn{1}{c}{95\% CI} & \multicolumn{1}{c}{$p$} & \multicolumn{1}{c}{Estimate} & \multicolumn{1}{c}{95\% CI} & \multicolumn{1}{c}{$p$} & \multicolumn{1}{c}{Estimate} & \multicolumn{1}{c}{95\% CI} & \multicolumn{1}{c}{$p$} \\
    \midrule
    (Intercept) & 3.234 & [3.078, 3.389] & \textbf{<0.001} & 3.716 & [3.526, 3.906] & \textbf{<0.001} & 3.222 & [3.019, 3.425] & \textbf{<0.001} \\
    \addlinespace
    \multicolumn{10}{l}{\textit{Main Effects}} \\
    Headline Congruence (HS) & 0.105 & [0.036, 0.175] & \textbf{0.003} & -0.187 & [-0.267, -0.106] & \textbf{<0.001} & 0.105 & [0.017, 0.193] & \textbf{0.020} \\
    \textsc{No Citation} (vs.\ \textsc{Control}) & 1.122 & [0.903, 1.341] & \textbf{<0.001} & 0.803 & [0.562, 1.044] & \textbf{<0.001} & -0.906 & [-1.228, -0.584] & \textbf{<0.001} \\
    \textsc{Citation} (vs.\ \textsc{Control}) & 0.995 & [0.783, 1.207] & \textbf{<0.001} & 0.635 & [0.403, 0.867] & \textbf{<0.001} & -0.993 & [-1.283, -0.703] & \textbf{<0.001} \\
    Political Spectrum (PS) & -0.032 & [-0.090, 0.026] & 0.279 & -0.024 & [-0.099, 0.050] & 0.526 & -0.040 & [-0.114, 0.034] & 0.291 \\
    \addlinespace
    \multicolumn{10}{l}{\textit{Interaction Effects}} \\
    HS $\times$ \textsc{No Citation} & -0.128 & [-0.242, -0.014] & \textbf{0.028} & 0.029 & [-0.087, 0.144] & 0.626 & -0.193 & [-0.364, -0.021] & \textbf{0.028} \\
    HS $\times$ \textsc{Citation} & -0.098 & [-0.211, 0.015] & 0.089 & 0.134 & [0.023, 0.245] & \textbf{0.018} & -0.024 & [-0.187, 0.140] & 0.778 \\
    PS $\times$ \textsc{No Citation} & -0.034 & [-0.123, 0.055] & 0.449 & 0.033 & [-0.072, 0.139] & 0.536 & -0.002 & [-0.139, 0.135] & 0.976 \\
    PS $\times$ \textsc{Citation} & -0.011 & [-0.097, 0.075] & 0.802 & -0.065 & [-0.165, 0.036] & 0.207 & 0.046 & [-0.075, 0.166] & 0.458 \\
    \addlinespace
    \multicolumn{10}{l}{\textit{Control Variables}} \\
    Age & -0.021 & [-0.092, 0.049] & 0.558 & 0.085 & [0.004, 0.166] & \textbf{0.040} & 0.035 & [-0.066, 0.136] & 0.502 \\
    Sex (Male) & 0.064 & [-0.075, 0.203] & 0.368 & 0.106 & [-0.055, 0.267] & 0.196 & 0.061 & [-0.137, 0.259] & 0.547 \\
    Headline Length & 0.016 & [-0.038, 0.070] & 0.562 & 0.024 & [-0.033, 0.082] & 0.411 & -0.088 & [-0.167, -0.008] & \textbf{0.031} \\
    Headline Difficulty & -0.213 & [-0.268, -0.159] & \textbf{<0.001} & -0.222 & [-0.280, -0.165] & \textbf{<0.001} & -0.336 & [-0.415, -0.256] & \textbf{<0.001} \\
    \bottomrule
  \end{tabular}
\end{table}

Unassisted participants trusted true headlines less and trusted false headlines more than participants who were assisted by the chatbot. As shown in Table \ref{tab:study1_effectiveness}, both chatbot conditions improved judgment substantially over unassisted \textsc{Control}, and they did so by similar amounts. For true headlines that were correctly labeled as true, the gain was $\beta = 1.122$ ($p < 0.001$) without citations and $\beta = 0.995$ ($p < 0.001$) with them. For rejecting false headlines, the gain was smaller than for accepting true headlines ($\beta = 0.803$ and $\beta = 0.635$, both $p < 0.001$).

Participants' political congruency with the headline impacted the effectiveness of the chatbot's advice. Unassisted, the more congruent a false headline was, the less readily participants rejected it ($\beta = -0.187$, $p < 0.001$), and the more congruent a true headline was, the more they trusted it ($\beta = 0.105$, $p = 0.003$). On the other hand, when the AI was present, greater congruence with a true headline slightly increased trust in that headline, both when AI was correct ($\beta = 0.105$, $p = 0.003$) and when AI was wrong ($\beta=0.105, p=0.020$).

\begin{figure}[ht]
  \centering
  \includegraphics[width=\linewidth]{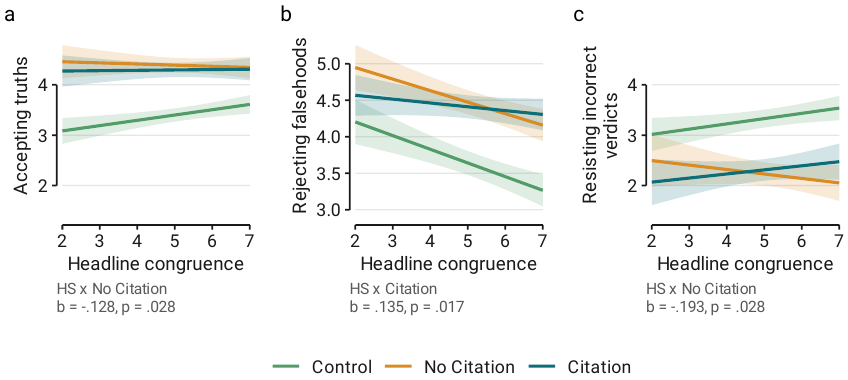}
  \caption{Predicted judgment as a function of headline congruence in Study~1.
  (a)~Accepting truths, (b)~rejecting falsehoods, and (c)~resisting incorrect verdicts.
  Lines are population-level predictions from the mixed models in Table~\ref{tab:study1_effectiveness}, holding continuous covariates at their sample means.
  Ribbons show 95\% confidence intervals.
  Panels (a) and (c) share a y-scale.
  The note under each panel is the significant congruence $\times$ condition interaction from that model.}
  \Description{Three line charts of predicted judgment against headline congruence from 2 to 7, with separate lines for Control, No Citation, and Citation, and ribbons for 95 percent confidence intervals. Panel a, Accepting truths, shows Control rising from about 3.1 to 3.6, while both chatbot lines stay near 4.3 to 4.4; the note reports HS times No Citation, b = -0.128, p = .028. Panel b, Rejecting falsehoods, shows all three lines declining as congruence rises, with Citation declining less steeply; the note reports HS times Citation, b = 0.135, p = .017. Panel c, Resisting incorrect verdicts, shows Control rising from about 3.0 to 3.5, No Citation declining from about 2.5 to 2.1, and Citation remaining near 2.1 to 2.5; the note reports HS times No Citation, b = -0.193, p = .028.}
  \label{fig:study1_interaction}
\end{figure}

Participants' trust in headlines significantly shifted when the chatbot was wrong.
As Table \ref{tab:study1_effectiveness}c shows, participants who saw an incorrect AI verdict on a true headline trusted that headline substantially less than unassisted participants did, whether or not the sources were cited (\textsc{No Citation}: $\beta = -0.906$, $p = 0.001$; \textsc{Citation}: $\beta = -0.993$, $p = 0.001$). The magnitude of this loss is comparable to the gain the chatbot produced when it was correct, so participants deferred to the verdict about as readily when it was mistaken as when it was accurate.

Because trust in false headlines is reverse-coded, the interactions in (b) have the opposite sign to those in (a) and (c) but mean the same thing: the chatbot weakened the effect of congruence on trust. For true headlines, \textsc{No Citation} flattened the unassisted headline-congruence boost, both when AI was correct (HS $\times$ \textsc{No Citation}: $\beta = -0.128$, $p = 0.028$; Figure~\ref{fig:study1_interaction}a) and when it was incorrect ($\beta = -0.193$, $p = 0.028$; Figure~\ref{fig:study1_interaction}c). On false headlines the conditions' roles were flipped: when assisted by AI, the same boost (a penalty on rejection) was significantly flattened when sources were cited (HS $\times$ \textsc{Citation}: $\beta = 0.134$, $p = 0.018$) but not when they were withheld (HS $\times$ \textsc{No Citation}: $\beta = 0.029$, $p = 0.626$), as Figure~\ref{fig:study1_interaction}b shows.

\begin{takeaway}
\item Citing the conversational LLM's sources improved how the chatbot was perceived but not how effective its advice was. That is, both the chatbot that showed citations and the one that did not shifted trust in news relative to unassisted control by about the same amount.
\item Fact-checking information from conversational LLMs significantly shifts trust in news, both when the agent's verdicts are correct and incorrect.
\item Participants who had high political congruency with false headlines tended to reject those falsehoods less, but using AI with source citations can lessen this effect (Figure \ref{fig:study1_interaction}b).

\end{takeaway}

\section{Study 2: The Distribution of Source Citations}
In the context of fact-checking political news, the \textit{distribution} of source citations may matter more than their mere \textit{presence}, given the influence of perceived source credibility on information trust. Accordingly, Study 2 examined how the political distribution of citations affected users' perceptions of chatbot transparency, fairness, and trustworthiness, as well as fact-checking effectiveness.


\subsection{Design}\label{sec:study2_design}
Study 2 replicated the between-subjects design of Study 1 with three new conditions that manipulate the political leaning of the in-text source citations. To systematically manipulate the political leaning of the sources presented to users, we implemented a strict domain filtering mechanism within the search tool. Depending on the experimental condition, the search results were restricted to specific sets of domains. These domains were grouped into \textit{left}, \textit{lean left}, \textit{center}, \textit{lean right} and \textit{right} political leanings using the AllSides Media Bias Chart  (Version 10.1)~\cite{allsides2024chart}. The complete list of sources used for each condition is provided in the supplement (Media Source List). This filtering was applied at the search API level through Exa's domain-inclusion parameter, so the agent's searches were limited to the designated domains; we report below how closely the resulting citations followed this restriction.

The new conditions in Study 2 were as follows:

\begin{itemize}
  \item \textbf{\textsc{Right}}: The chatbot interface displayed only \textit{lean right} and \textit{right} source citations or third-party fact-checking source citations (e.g., Snopes). Additionally, \textit{lean right} citations were colored in light red and \textit{right} citations were colored in dark red.
  \item \textbf{\textsc{Left}}: The chatbot interface displayed only \textit{lean left} and \textit{left} source citations or third-party fact-checking source citations. Additionally, \textit{lean left} citations were colored in light blue and \textit{left} citations were colored in dark blue.
  \item \textbf{\textsc{Balanced}}: The chatbot interface displayed source citations that were balanced across all political leaning groups including \textit{center}. Again, third-party fact-checking source citations could be included. \textit{Center} citations were colored in purple, while \textit{lean left}, \textit{left}, \textit{lean right}, and \textit{right} citations were colored in red and blue as described above.
\end{itemize}

Each partisan condition therefore varied several features together: the outlets the search tool could retrieve, the explanation the chatbot generated from them, and the color-coded citation badges that signaled the outlets' leaning. We treat each condition as this combined source configuration. The conversational agent's behavior was again controlled via a system prompt that mimicked that of Study 1. However, for the \textsc{Balanced} condition, the prompt also explicitly directed the model to cite at least one source from the \textit{left}, \textit{center}, and \textit{right} to ensure a multi-perspective synthesis. Likewise, the \textsc{Left} and \textsc{Right} prompts directed the model to cite at least three sources from the assigned side (\textit{left}/\textit{lean left} or \textit{right}/\textit{lean right}). All citation conditions were also asked to cite one or two fact-checking sources.

In our analysis, these three new conditions were compared to the \textsc{Citation} condition from Study 1. We make this comparison in order to show the effects of the source distribution manipulations relative to the default behavior of GPT-5.1 with Exa web search. Because \textsc{Balanced} shares the partisan conditions' restricted search and colored citation badges, we also report the same models with \textsc{Balanced} as the reference; this re-referencing did not change the outcomes (see Study 2 Models Re-referenced to Balanced in the supplement). We logged every in-text citation shown to participants and classified each cited domain by the AllSides categories used for the filter (see Citation Fidelity in the supplement).


\paragraph{Recoding by Source Congruence.} Participants were randomly assigned to a condition regardless of their own political leaning. Source congruence (Section~\ref{sec:analytic}) grouped the participants into 106 \textsc{Congruent}, 86 \textsc{Incongruent}, and 50 \textsc{Moderate}.

\subsection{Participants}
We recruited participants via Prolific using the same politically representative sampling strategy as in Study~1.
These participants did not take part in Study~1. Again like Study 1, Study 2 was deployed in two batches, one in December 2025 and another round in March 2026.
They were randomly assigned to \textsc{Left} ($n=127$), \textsc{Right} ($n=116$), or \textsc{Balanced} ($n=123$), yielding a sample of $N=366$.
The sample had a mean age of $46.85$ years ($SD=15.45$). Sex again came from Prolific profiles: $186$ participants were female, $176$ were male, and $4$ had no available record.
Mean political orientation was $3.79$ ($SD=1.93$) on the same 7-point scale ($43.3\%$ liberal at 1--3, $20.3\%$ moderate at 4, $36.4\%$ conservative at 5--7).
As described above, analyses of these conditions use the \textsc{Citation} condition from Study~1 as the reference comparison.
Demographics by condition are reported in the supplement (Participant Demographics).

\subsection{Results}
\subsubsection{Chatbot Accuracy During Study 2} In Study 2, the chatbot's error profile matched Study~1's: the agent was correct on 60.4\% of true headlines and was correct on 99.6\% of false headlines. For true headlines, the chatbot was correct on 61.0\% of trials in \textsc{Citation}, 60.1\% in \textsc{Left}, 54.1\% in \textsc{Right}, and 66.3\% in \textsc{Balanced}, and on 53.9\% for \textsc{Congruent} and 58.5\% for \textsc{Incongruent} participants; no condition differed significantly from \textsc{Citation} (all $p \geq 0.119$), nor did \textsc{Incongruent} from \textsc{Congruent} ($p = 0.168$; logistic mixed models, see LLM Performance in the supplement). Participants received a mean of 1.58 incorrect AI verdicts ($SD=1.07$, median=1, range 0--4), which is nearly identical to Study 1.

\begin{figure}[ht]
  \centering
  \subfloat[\centering Perceptions by condition]{{{\includegraphics[trim=0 0cm 0cm 0,clip,width=7.2cm]{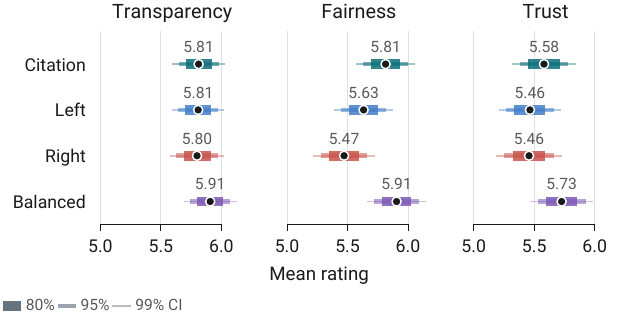} }}}
  \subfloat[\centering Perceptions with the partisan conditions recoded by congruence with participants]{{{\includegraphics[trim=0 0cm 0cm 0,clip,width=7.2cm]{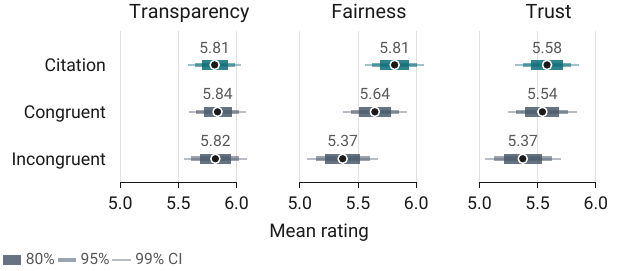} }}}
  \caption{(a) Perceived transparency, fairness, and trust by condition in Study 2 (\textsc{Citation}, \textsc{Left}, \textsc{Right}, \textsc{Balanced}). (b) Perceptions in Study 2 with the partisan label conditions recoded by source congruence with the participant's political leaning (\textsc{Citation}, \textsc{Congruent}, \textsc{Incongruent}; moderates excluded, whereas Table~\ref{tab:study2_perceptions_congruence} retains them as a separate \textsc{Moderate} condition). In both panels, points are group means labeled with their value and the nested bars show 80\%, 95\%, and 99\% confidence intervals, thick to thin. The panels are descriptive, showing where each condition falls on the 1--7 scale; the significance tests for these contrasts are reported in Tables~\ref{tab:study2_perceptions_source} and~\ref{tab:study2_perceptions_congruence}.}
  \Description{Two sets of forest-style panels of mean ratings on a 5.0 to 6.0 scale for Transparency, Fairness, and Trust, with nested 80, 95, and 99 percent confidence intervals. In panel a, Citation means are 5.81, 5.81, and 5.58; Left means are 5.81, 5.63, and 5.46; Right means are 5.80, 5.47, and 5.46; Balanced means are 5.91, 5.91, and 5.73. In panel b, Citation means are again 5.81, 5.81, and 5.58; Congruent means are 5.84, 5.64, and 5.54; Incongruent means are 5.82, 5.37, and 5.37.}
  \label{fig:rq1_study2}
\end{figure}

\subsubsection{Participant Behavior During Study 2}
Participants in Study 2 used the chatbot much as in Study 1 (Table~\ref{tab:behavior_study2}), again with brief hovers (median $0.04$ seconds) and few clicks. Compared with \textsc{Citation}, participants in \textsc{Balanced} spent longer on each headline ($p=0.027$, Holm-corrected); no other contrast in time, prompts, hovering, or clicking was significant, including those for \textsc{Congruent}, \textsc{Incongruent}, and \textsc{Moderate} participants.

\begin{table}[ht]
  \centering
  \caption{Participant behavior by condition in Study 2; columns as in Table~\ref{tab:behavior_study1}. $^{*}$Differs from \textsc{Citation} (Study~1), $p<0.05$ (Mann--Whitney $U$ tests on participant means, Holm-corrected separately for assigned and recoded conditions).}
  \label{tab:behavior_study2}
  \small
  \begin{tabular}{l c c c c c c c}
    \toprule
    & \multicolumn{2}{c}{Time per headline (s)} & Prompts per & Trials with & Hovered & Hovered & Clicked \\
    \cmidrule(lr){2-3}
    Condition & Mdn & $M$ & headline, $M$ & follow-up (\%) & a badge (\%) & $\geq$1 s (\%) & a source (\%) \\
    \midrule
    \textsc{Citation} (Study~1) & 53.4 & 76.5 & 1.17 & 12.8 & 72.8 & 8.0 & 4.0 \\
    \addlinespace
    \textsc{Left}        & 60.5 & 77.4 & 1.19 & 14.6 & 76.8 & 12.8 & 1.6 \\
    \textsc{Right}       & 62.9 & 89.2 & 1.26 & 16.5 & 80.2 & 14.7 & 3.4 \\
    \textsc{Balanced}    & 66.1$^{*}$ & 85.1 & 1.17 & 13.4 & 77.0 & 9.0 & 1.6 \\
    \addlinespace
    \multicolumn{8}{l}{\textit{Recoded by source congruence}} \\
    \textsc{Congruent}   & 60.7 & 88.0 & 1.24 & 15.1 & 80.8 & 9.6 & 1.0 \\
    \textsc{Incongruent} & 62.2 & 80.3 & 1.23 & 16.8 & 77.9 & 15.1 & 4.7 \\
    \textsc{Moderate}    & 63.1 & 79.0 & 1.19 & 14.6 & 76.0 & 20.0 & 2.0 \\
    \bottomrule
  \end{tabular}
\end{table}

\begin{table}[ht!]
  \centering
  \caption{Linear Model Results for Perceptions of the Chatbot in Study 2 with the partisan conditions recoded by source congruence, whether the cited sources leaned the same way as the participant ($n=366$). \textsc{Congruent} and \textsc{Incongruent} pair the participant with sources that align or against with their leaning, and participants at the midpoint of the spectrum form the \textsc{Moderate} cell. \textsc{Balanced} is an unrecoded condition. The randomized comparison is against \textsc{Citation} appears in Table~\ref{tab:study2_perceptions_source}. The political spectrum is omitted, because this coding already carries it inside the condition labels. Outcomes are rank inverse-normal transformed and the three condition contrasts are Holm-corrected within each outcome.}
  \label{tab:study2_perceptions_congruence}
  \small
  \setlength{\tabcolsep}{2.5pt}
  \begin{tabular}{l r c c r c c r c c}
    \toprule
    & \multicolumn{3}{c}{(a) Transparency} & \multicolumn{3}{c}{(b) Fairness} & \multicolumn{3}{c}{(c) Trust} \\
    \cmidrule(lr){2-4} \cmidrule(lr){5-7} \cmidrule(lr){8-10}
    Predictors & \multicolumn{1}{c}{Estimate} & \multicolumn{1}{c}{95\% CI} & \multicolumn{1}{c}{$p$} & \multicolumn{1}{c}{Estimate} & \multicolumn{1}{c}{95\% CI} & \multicolumn{1}{c}{$p$} & \multicolumn{1}{c}{Estimate} & \multicolumn{1}{c}{95\% CI} & \multicolumn{1}{c}{$p$} \\
    \midrule
    (Intercept) & 0.059 & [-0.187, 0.304] & 0.640 & 0.240 & [-0.005, 0.486] & 0.056 & 0.032 & [-0.214, 0.278] & 0.799 \\
    \addlinespace
    \multicolumn{10}{l}{\textit{Main Effects}} \\
    \textsc{Congruent} (vs.\ \textsc{Citation}) & 0.032 & [-0.213, 0.278] & 1.000 & -0.170 & [-0.415, 0.076] & 0.352 & -0.035 & [-0.280, 0.211] & 0.783 \\
    \textsc{Incongruent} (vs.\ \textsc{Citation}) & 0.017 & [-0.245, 0.278] & 1.000 & -0.413 & [-0.674, -0.151] & \textbf{0.006} & -0.189 & [-0.451, 0.073] & 0.475 \\
    \textsc{Moderate} (vs.\ \textsc{Citation}) & -0.140 & [-0.448, 0.168] & 1.000 & -0.176 & [-0.485, 0.132] & 0.352 & -0.222 & [-0.530, 0.087] & 0.475 \\
    \addlinespace
    \multicolumn{10}{l}{\textit{Control Variables}} \\
    Age & -0.013 & [-0.110, 0.085] & 0.799 & 0.022 & [-0.076, 0.120] & 0.657 & -0.029 & [-0.126, 0.069] & 0.568 \\
    Sex (Male) & -0.160 & [-0.354, 0.033] & 0.105 & -0.009 & [-0.203, 0.185] & 0.927 & 0.117 & [-0.076, 0.311] & 0.235 \\
    AI Incorrect Verdicts & 0.005 & [-0.085, 0.095] & 0.912 & -0.049 & [-0.139, 0.042] & 0.291 & -0.011 & [-0.101, 0.080] & 0.813 \\
    \bottomrule
  \end{tabular}
\end{table}
  
\subsubsection{Perceptions of the Chatbot's Transparency, Fairness, and Trustworthiness}


Figure~\ref{fig:rq1_study2}a reports mean perceived transparency, fairness, and trust for each condition in Study~2. Figure~\ref{fig:rq1_study2}b shows the same means with \textsc{Left} and \textsc{Right} participants regrouped by source congruence (Section~\ref{sec:analytic}); for example, a liberal participant in \textsc{Left} is \textsc{Congruent}. Tables \ref{tab:study2_perceptions_congruence} test these comparisons, again controlling for participants' demographics and the number of incorrect verdicts they received, with the political spectrum entered in the randomized comparison only. For ease of interpretation, we show the conditions recoded into participant congruency with the condition in Table \ref{tab:study2_perceptions_congruence}. We show the same model with the conditions as randomly assigned, without this recoding, in Table~\ref{tab:study2_perceptions_source} in the Appendix.
We found that perceived fairness decreased when the cited sources ran against the participant's own leaning ($\beta = -0.413$, $p = 0.006$, or $0.45$ scale points) but did not increase when those citations were congruent with the participant's own leaning ($\beta = -0.170$, $p = 0.352$). In the Study~2 mediation model (see the same supplement section), \textsc{Incongruent} citations had a negative indirect effect on trust through fairness ($-0.213$, 95\% CI $[-0.361, -0.068]$, $p = 0.017$), although their total effect on trust was not significant.

We found no evidence that the demographic controls or the number of incorrect verdicts a participant saw impacted perceptions of transparency, fairness, or trustworthiness. Descriptively, trust in the chatbot again varied little with political orientation: liberal, moderate, and conservative participants were at most $0.23$ points apart in each Study~2 condition (see Trust by Political Orientation in the supplement).

\subsubsection{Intervention Effectiveness}
In Table \ref{tab:study2_effectiveness_congruence}, we show the results of linear mixed-effects models for (a) accepting truths, (b) rejecting falsehoods, and (c) resisting incorrect verdicts. For ease of interpretation, we again recoded the \textsc{Left} and \textsc{Right} conditions by source congruence (Section~\ref{sec:analytic}), as was done for the perception measures in Figure~\ref{fig:rq1_study2}b. This model leaves out the political spectrum, which the recoding has already absorbed into the condition labels themselves. Each condition is compared to the \textsc{Citation} condition from Study~1. Study~1 (Section~\ref{sec:study1_design}) kept the chatbot's search configuration fixed and varied whether its sources were shown; Study~2 does the reverse, keeping the citation display identical to \textsc{Citation} and varying only which outlets the sources came from.

Because the domain filter changed what the chatbot could retrieve as well as which outlets it cited, two features of these models limit alternative explanations based on the retrieved evidence. First, \textsc{Congruent} and \textsc{Incongruent} each combine participants from \textsc{Left} and \textsc{Right}, so both groups drew on the same two source pools and differ in how those pools align with the reader. Weaker evidence in either pool would be expected to lower trust in both groups rather than in \textsc{Incongruent} alone. Second, because the models are estimated separately by verdict correctness (Section~\ref{sec:analytic}), any effect of the source pools on the chatbot's accuracy does not enter these contrasts.

\begin{table}[ht]
  \centering
  \caption{Linear Mixed Model Results for Intervention Effectiveness in Study 2, with the \textsc{Left} and \textsc{Right} conditions recoded by source congruence (\textsc{Citation} as reference).  The political spectrum is omitted. Headline congruence (HS) is centered at the scale midpoint (4).Columns (a) and (b) cover trials on which the chatbot returned the correct verdict; column (c) covers true headlines the chatbot wrongly called false, where a higher rating means the participant resisted the mistaken verdict.}
  \label{tab:study2_effectiveness_congruence}
  \footnotesize
  \setlength{\tabcolsep}{2.5pt}
  \begin{tabular}{l r c c r c c r c c}
    \toprule
    & \multicolumn{3}{c}{(a) Accepting Truths ($n=1160$)} & \multicolumn{3}{c}{(b) Rejecting Falsehoods ($n=1928$)} & \multicolumn{3}{c}{(c) Resisting Incorrect Verdicts ($n=761$)} \\
    \cmidrule(lr){2-4} \cmidrule(lr){5-7} \cmidrule(lr){8-10}
    Predictors & \multicolumn{1}{c}{Estimate} & \multicolumn{1}{c}{95\% CI} & \multicolumn{1}{c}{$p$} & \multicolumn{1}{c}{Estimate} & \multicolumn{1}{c}{95\% CI} & \multicolumn{1}{c}{$p$} & \multicolumn{1}{c}{Estimate} & \multicolumn{1}{c}{95\% CI} & \multicolumn{1}{c}{$p$} \\
    \midrule
    (Intercept) & 4.223 & [4.039, 4.407] & \textbf{<0.001} & 4.343 & [4.171, 4.515] & \textbf{<0.001} & 2.394 & [2.087, 2.700] & \textbf{<0.001} \\
    \addlinespace
    \multicolumn{10}{l}{\textit{Main Effects}} \\
    Headline congruence (HS)  & 0.024 & [-0.062, 0.111] & 0.579 & -0.074 & [-0.146, -0.003] & \textbf{0.042} & 0.069 & [-0.079, 0.217] & 0.361 \\
    \textsc{Congruent} (vs.\ \textsc{Citation}) & -0.039 & [-0.284, 0.206] & 0.754 & 0.021 & [-0.203, 0.245] & 0.856 & 0.000 & [-0.357, 0.357] & 1.000 \\
    \textsc{Incongruent} (vs.\ \textsc{Citation}) & -0.537 & [-0.794, -0.279] & \textbf{<0.001} & 0.129 & [-0.110, 0.367] & 0.291 & 0.000 & [-0.383, 0.383] & 0.998 \\
    \textsc{Moderate} (vs.\ \textsc{Citation}) & -0.045 & [-0.675, 0.585] & 0.889 & -0.033 & [-0.625, 0.558] & 0.912 & 0.294 & [-0.928, 1.516] & 0.637 \\
    \textsc{Balanced} (vs.\ \textsc{Citation}) & -0.014 & [-0.244, 0.215] & 0.902 & 0.097 & [-0.121, 0.315] & 0.384 & 0.325 & [-0.062, 0.711] & 0.100 \\
    \addlinespace
    \multicolumn{10}{l}{\textit{Interaction Effects}} \\
    HS $\times$ \textsc{Congruent} & 0.061 & [-0.066, 0.188] & 0.344 & -0.030 & [-0.132, 0.073] & 0.569 & 0.007 & [-0.204, 0.217] & 0.948 \\
    HS $\times$ \textsc{Incongruent} & 0.253 & [0.120, 0.386] & \textbf{<0.001} & -0.035 & [-0.146, 0.075] & 0.534 & -0.129 & [-0.351, 0.092] & 0.253 \\
    HS $\times$ \textsc{Moderate} & -0.033 & [-0.332, 0.267] & 0.829 & 0.078 & [-0.204, 0.359] & 0.588 & -0.127 & [-0.747, 0.494] & 0.689 \\
    HS $\times$ \textsc{Balanced} & 0.035 & [-0.085, 0.156] & 0.566 & 0.010 & [-0.092, 0.112] & 0.845 & -0.141 & [-0.356, 0.073] & 0.197 \\
    \addlinespace
    \multicolumn{10}{l}{\textit{Control Variables}} \\
    Age & -0.034 & [-0.102, 0.035] & 0.338 & -0.046 & [-0.115, 0.023] & 0.192 & 0.073 & [-0.037, 0.183] & 0.193 \\
    Sex (Male) & 0.070 & [-0.066, 0.206] & 0.312 & 0.160 & [0.023, 0.298] & \textbf{0.022} & -0.027 & [-0.244, 0.189] & 0.805 \\
    Headline Length & 0.033 & [-0.030, 0.095] & 0.304 & 0.023 & [-0.034, 0.080] & 0.434 & -0.001 & [-0.168, 0.165] & 0.986 \\
    Headline Difficulty & -0.120 & [-0.184, -0.055] & \textbf{<0.001} & -0.120 & [-0.176, -0.063] & \textbf{<0.001} & -0.078 & [-0.227, 0.070] & 0.301 \\
    \bottomrule
  \end{tabular}
\end{table}

\captionsetup[subfigure]{labelformat=empty}
\begin{figure}[ht!]
  \centering
  \subfloat[\centering ]{{{\includegraphics[trim=0 0cm 0cm 0,clip,width=10cm]{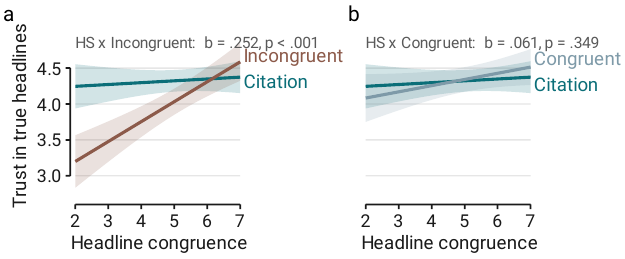} }}}
  \caption{Predicted trust in true headlines when the cited sources lean against (a) or toward (b) the participant's own side, each compared with \textsc{Citation}. The line labels \textsc{Incongruent} and \textsc{Congruent} refer to the cited sources' leaning relative to the participant (source congruence); the x-axis is headline congruence, the match between the headline and the participant.  Lines are population-level predictions from the mixed model in Table~\ref{tab:study2_effectiveness_congruence}a.
  Ribbons show 95\% confidence intervals.
  The interaction notes report HS $\times$ \textsc{Incongruent}: $b = 0.252$, $p < .001$, and HS $\times$ \textsc{Congruent}: $b = 0.061$, $p = .349$.}
  \Description{Two line charts of predicted trust in true headlines against headline congruence from 2 to 7, with ribbons for 95 percent confidence intervals. Panel a compares Incongruent citations with Citation. The Incongruent line rises from about 3.2 at congruence 2 to about 4.6 at congruence 7, while the Citation line stays near 4.3 to 4.4. The note reports HS times Incongruent, b = 0.252, p less than .001. Panel b compares Congruent citations with Citation. Both lines rise gently from about 4.1 to about 4.4. The note reports HS times Congruent, b = 0.061, p = .349.}
  \label{fig:study2_interactions}
\end{figure}

\begin{table}[ht!]
  \centering
  \caption{Study 2 simple effects of condition contrasts against
  \textsc{Citation} at different levels of participant political spectrum
  and headline congruence (accepting truths).}
  \label{tab:study2_simple_effects}

  \small
  \setlength{\tabcolsep}{3.5pt}

  \begin{subtable}{\textwidth}
    \centering
    \caption{Condition contrasts at each level of participant political
    spectrum. Spectrum~4, a moderate participant, is where each contrast
    equals that condition's coefficient in
    Table~\ref{tab:study2_effectiveness_source}a.}
    \label{tab:study2_simple_effects_ps}

    \begin{tabular}{c r c c r c c r c c}
      \toprule
      & \multicolumn{3}{c}{\textsc{Left} vs.\ \textsc{Citation}}
      & \multicolumn{3}{c}{\textsc{Right} vs.\ \textsc{Citation}}
      & \multicolumn{3}{c}{\textsc{Balanced} vs.\ \textsc{Citation}} \\
      \cmidrule(lr){2-4} \cmidrule(lr){5-7} \cmidrule(lr){8-10}
      Spectrum
      & \multicolumn{1}{c}{Est.}
      & \multicolumn{1}{c}{95\% CI}
      & \multicolumn{1}{c}{$p$}
      & \multicolumn{1}{c}{Est.}
      & \multicolumn{1}{c}{95\% CI}
      & \multicolumn{1}{c}{$p$}
      & \multicolumn{1}{c}{Est.}
      & \multicolumn{1}{c}{95\% CI}
      & \multicolumn{1}{c}{$p$} \\
      \midrule
      1 & 0.006 & [-0.350, 0.363] & 0.971
        & -0.401 & [-0.791, -0.011] & \textbf{0.044}
        & -0.178 & [-0.516, 0.160] & 0.302 \\
      2 & -0.098 & [-0.389, 0.193] & 0.511
        & -0.361 & [-0.681, -0.041] & \textbf{0.027}
        & -0.119 & [-0.396, 0.158] & 0.401 \\
      3 & -0.202 & [-0.450, 0.046] & 0.110
        & -0.320 & [-0.590, -0.051] & \textbf{0.020}
        & -0.059 & [-0.296, 0.178] & 0.623 \\
      4 & -0.306 & [-0.545, -0.067] & \textbf{0.012}
        & -0.280 & [-0.532, -0.028] & \textbf{0.029}
        & -0.000 & [-0.230, 0.230] & 1.000 \\
      5 & -0.410 & [-0.678, -0.143] & \textbf{0.003}
        & -0.239 & [-0.513, 0.034] & 0.086
        & 0.059 & [-0.198, 0.317] & 0.652 \\
      6 & -0.514 & [-0.838, -0.190] & \textbf{0.002}
        & -0.199 & [-0.525, 0.127] & 0.232
        & 0.119 & [-0.193, 0.430] & 0.456 \\
      7 & -0.618 & [-1.015, -0.222] & \textbf{0.002}
        & -0.158 & [-0.556, 0.239] & 0.435
        & 0.178 & [-0.203, 0.559] & 0.360 \\
      \bottomrule
    \end{tabular}
  \end{subtable}

  \vspace{1em}

  \begin{subtable}{\textwidth}
    \centering
    \caption{Recoded condition contrasts at each level of headline congruence. Headline congruence~4, the scale midpoint, is where each contrast corresponds to that condition's coefficient in Table~\ref{tab:study2_effectiveness_congruence}a; the two differ slightly because these contrasts come from the same model fitted without \textsc{Balanced} participants.}
    \label{tab:study2_simple_effects_congruence}

    \begin{tabular}{c r c c r c c}
      \toprule
      & \multicolumn{3}{c}{\textsc{Congruent} vs.\ \textsc{Citation}}
      & \multicolumn{3}{c}{\textsc{Incongruent} vs.\ \textsc{Citation}} \\
      \cmidrule(lr){2-4} \cmidrule(lr){5-7}
      Headline Congruence
      & \multicolumn{1}{c}{Estimate}
      & \multicolumn{1}{c}{95\% CI}
      & \multicolumn{1}{c}{$p$}
      & \multicolumn{1}{c}{Estimate}
      & \multicolumn{1}{c}{95\% CI}
      & \multicolumn{1}{c}{$p$} \\
      \midrule
      2 & -0.150 & [-0.603, 0.303] & 0.516
        & -1.037 & [-1.513, -0.561] & \textbf{<0.001} \\
      3 & -0.093 & [-0.437, 0.252] & 0.598
        & -0.782 & [-1.144, -0.420] & \textbf{<0.001} \\
      4 & -0.035 & [-0.291, 0.220] & 0.788
        & -0.527 & [-0.796, -0.259] & \textbf{<0.001} \\
      5 & 0.022 & [-0.191, 0.235] & 0.836
        & -0.272 & [-0.495, -0.049] & \textbf{0.017} \\
      6 & 0.080 & [-0.163, 0.323] & 0.518
        & -0.017 & [-0.270, 0.236] & 0.894 \\
      7 & 0.138 & [-0.188, 0.463] & 0.407
        & 0.238 & [-0.101, 0.577] & 0.169 \\
      \bottomrule
    \end{tabular}
  \end{subtable}

\end{table}

Incongruent citations reduced trust in true headlines substantially ($\beta = -0.537$, $p < 0.001$), whereas congruent ($\beta = -0.039$, $p = 0.754$) and \textsc{Moderate} ($\beta = -0.045$, $p = 0.889$) citations did not differ from \textsc{Citation}. That penalty was moderated by headline congruence (HS $\times$ \textsc{Incongruent}: $\beta = 0.253$, $p < 0.001$), as Figure~\ref{fig:study2_interactions} shows: incongruent citations reduced trust the most on true headlines that were themselves incongruent with the participant ($\beta = -1.037$, $p < 0.001$, at headline congruence~2), and the gap closed when the headline was more congruent ($\beta = -0.017$, $p = 0.894$, at~6; Table~\ref{tab:study2_simple_effects_congruence}). On false headlines, no condition differed from \textsc{Citation}, and headline congruence moderated none of these contrasts (all $p \geq 0.291$; Table~\ref{tab:study2_effectiveness_congruence}b); the conditions as randomly assigned showed the same null result (all $p \geq 0.077$; Table~\ref{tab:study2_effectiveness_source}b).

In Table \ref{tab:study2_effectiveness_source} of the Appendix, we show the same model with conditions as randomly assigned, without the congruence recoding. Both the \textsc{Left} and \textsc{Right} citation distributions significantly reduced trust in true headlines relative to \textsc{Citation} (\textsc{Left}: $\beta = -0.306$, $p = 0.012$; \textsc{Right}: $\beta = -0.280$, $p = 0.029$). This penalty differed based on the headline's political congruence with the participant. Relative to \textsc{Citation}, participants in the \textsc{Left} condition trusted incongruent true headlines less and congruent ones more (HS $\times$ \textsc{Left}: $\beta = 0.153$, $p = 0.013$); the \textsc{Right} condition showed the same pattern, but it did not reach significance (HS $\times$ \textsc{Right}: $\beta = 0.111$, $p = 0.098$).

Table~\ref{tab:study2_simple_effects_ps} reports the same contrasts across the political spectrum, and the two partisan distributions mirrored each other.
\textsc{Left} citations cost trust among moderate and conservative participants (spectrum 4--7, $\beta = -0.306$ to $-0.618$) but not among liberal ones, whereas \textsc{Right} citations cost trust among liberal and moderate participants (spectrum 1--3, $\beta = -0.401$ to $-0.320$) and not among conservative ones.
\textsc{Balanced} again did not differ from \textsc{Citation} at any point on the spectrum. Table~\ref{tab:study2_simple_effects_congruence} gives both contrasts at each level of headline congruence, showing a similar pattern. \textsc{Incongruent} citations cost trust for every headline below headline congruence~6
, whereas \textsc{Congruent} citations never differ from \textsc{Citation} at any level.

We found no evidence that the citation distribution impacted the effectiveness of fact-checking information when the verdict was wrong. In Table \ref{tab:study2_effectiveness_congruence}c \textsc{Incongruent} citations were no different from the \textsc{Citation} condition ($\beta = -0.023$, $p = 0.905$). 
Table \ref{tab:study2_effectiveness_source}c in the Appendix tells the same story: no condition shifted trust in true headlines the chatbot mislabelled relative to \textsc{Citation} (all $p \geq 0.132$), and neither headline congruence nor participant ideology moderated any contrast.

Using \textsc{Balanced} as the reference instead gave the same results: \textsc{Incongruent} citations lowered perceived fairness and trust in true headlines, and no other condition differed (see Study 2 Models Re-referenced to Balanced in the supplement). In the effectiveness models, the \textsc{Incongruent} penalty on true headlines ($\beta = -0.538$, $p < 0.001$) again shrank as headline congruence rose (HS $\times$ \textsc{Incongruent}: $\beta = 0.209$, $p = 0.003$).

\begin{takeaway}
    \item We find some evidence that the distribution of sources used and cited by conversational LLMs impacts users' perceptions of the chatbot's fairness.
    \item The distribution of sources used and cited by conversational LLMs impacts the effectiveness of the fact-checking information generated, particularly when verifying politically incongruent true news. Still, conversational LLMs that use and cite sources that are incongruent with the user's political leaning can be effective.
\end{takeaway}

\section{Qualitative Analysis of Perceptions of the Chatbot}

To complement the quantitative measures, we analyzed participants' optional open-ended explanations of how the chatbot influenced their perceptions of transparency, fairness, and trustworthiness. These questions were asked only in the second batch of Study 1 and Study 2 (March 2026), immediately after each corresponding perception measure. They did not mention sources, citations, or interface design, allowing participants to identify what mattered to them. The questions are provided in the supplement (Survey Instruments) and, together with the perception measures, comprised the first part of the post-task survey.

We conducted manual open coding of the responses, generating inductive codes from short text segments, iteratively consolidating related codes, and summarizing recurring dimensions in participants' accounts. Alongside this process, we wrote analytic memos on emerging patterns and retained representative quotations to capture nuances that could not be characterized by the categories alone.
This process yielded five analytic categories that capture how participants reasoned about their perception of the chatbot: \textit{source disclosure} (whether and how sources were shown or withheld), \textit{source quality} (judgments of outlet credibility, familiarity, or mix), \textit{evidence and reasoning} (verdicts, rationales, and evidential structure), \textit{balance and bias} (perceived slant, partisanship, or impartiality), and \textit{verification and agency} (opportunities to check, dig deeper, or decide for oneself). 

\begin{figure}[ht!]
  \centering
  \includegraphics[width=\textwidth]{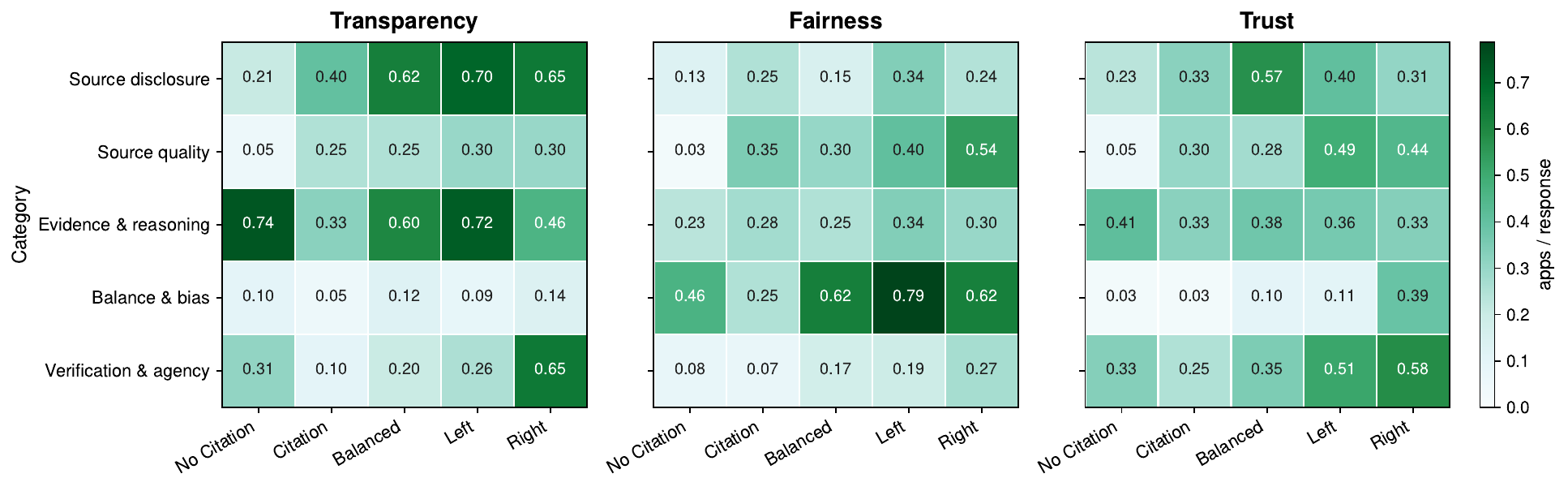}
  \caption{Category intensity across conditions (mean code applications per response), for open-ended explanations of perceived transparency, fairness, and trust. Rows are the five analytic categories from open coding; columns are interface conditions. Darker cells indicate denser use of that category in participants' accounts.
  The highest cells are Evidence and reasoning under \textsc{No Citation} for transparency (0.74), Balance and bias under \textsc{Left} for fairness (0.79), and Verification and agency under \textsc{Right} for trust (0.58).}
  \Description{Three heatmaps of mean code applications per response, with rows Source disclosure, Source quality, Evidence and reasoning, Balance and bias, and Verification and agency, and columns No Citation, Citation, Balanced, Left, and Right. Darker green marks higher intensity on a scale from 0.0 to 0.7. Transparency values, in that column order, are Source disclosure 0.21, 0.40, 0.62, 0.70, 0.65; Source quality 0.05, 0.25, 0.25, 0.30, 0.30; Evidence and reasoning 0.74, 0.33, 0.60, 0.72, 0.46; Balance and bias 0.10, 0.05, 0.12, 0.09, 0.14; Verification and agency 0.31, 0.10, 0.20, 0.26, 0.65. Fairness values are Source disclosure 0.13, 0.25, 0.15, 0.34, 0.24; Source quality 0.03, 0.35, 0.30, 0.40, 0.54; Evidence and reasoning 0.23, 0.28, 0.25, 0.34, 0.30; Balance and bias 0.46, 0.25, 0.62, 0.79, 0.62; Verification and agency 0.08, 0.07, 0.17, 0.19, 0.27. Trust values are Source disclosure 0.23, 0.33, 0.57, 0.40, 0.31; Source quality 0.05, 0.30, 0.28, 0.49, 0.44; Evidence and reasoning 0.41, 0.33, 0.38, 0.36, 0.33; Balance and bias 0.03, 0.03, 0.10, 0.11, 0.39; Verification and agency 0.33, 0.25, 0.35, 0.51, 0.58.}
  \label{fig:category_intensity}
\end{figure}

We coded 608 responses from 203 participants. The median length of the responses is 14 words ($M=16.86, SD=12.20$). Each response can be coded by multiple categories. Figure~\ref{fig:category_intensity} shows the mean number of code applications per response for each category, separately for explanations of transparency, fairness, and trust, across the five interface conditions. 
Higher values indicate that a category was a more frequent interpretive resource in that cell.

The intensity map reveals that participants did not use the same criteria for all three perceptions.
When explaining transparency, responses concentrated on \textit{evidence and reasoning} and \textit{source disclosure}.
Under \textsc{No Citation}, evidence and reasoning was especially dense (participants grounded transparency in clear verdicts and rationales when named outlets were unavailable), whereas source disclosure intensified once citations were visible, especially in \textsc{Left}, \textsc{Right}, and \textsc{Balanced}.
When explaining fairness, \textit{balance and bias} dominated, especially in the partisan and balanced citation conditions. When explaining trust, intensity shifted toward \textit{verification and agency} and, under \textsc{Balanced} or partisan conditions, toward \textit{source disclosure} and \textit{source quality}. We next examine these patterns qualitatively.

\paragraph{\textbf{Transparency as explainable process and inspectable sources when available.}}
Participants described transparency primarily as seeing \emph{how} a verdict was produced: a clear true/false stance followed by reasons and evidence.
One participant in \textsc{No Citation} wrote ``\textit{I thought the responses were very transparent and easy to understand. It answered sometimes with a simple, yes/no, true/false, and followed it up with evidence to support its claim. It engaged in no subterfuge [\ldots{}]}''.
Another valued ``\textit{results showing how they were found, and options to investigate too.}''
This helps explain the high evidence-and-reasoning intensity under \textsc{No Citation}: without visible citations, accountable explanation became the main transparency cue. However, it can be a fragile one.
As one participant cautioned, ``\textit{while the answers seem well researched, nothing says it's not just well explained falsehood}.''

When citations were shown, reasoning and sourcing often fused.
Participants reported that the chatbot ``\textit{explained its reasoning in a clear way and gave supporting sources, which made the verdict easier to understand},'' or ``\textit{cited sources and often found the exact quote the headline was referring to}'' (both \textsc{Citation}).
In partisan conditions, source disclosure is still appreciated: ``\textit{The chatbot was transparent in that it identified easily researched source materials\ldots{} Without that transparency, I would have been more suspicious}'' (\textsc{Left}, \textsc{Incongruent}).
Yet disclosure did not settle transparency.
Some still wanted ``\textit{more detail about how it weighed conflicting information}'' (\textsc{Balanced}). Across conditions, transparency was perceived as an explainable, inspectable trail of reasoning; citations amplified it but did not replace demands to inspect how sources were used differently by the chatbot.


\paragraph{\textbf{Fairness as rhetorical neutrality until source composition becomes a fairness cue.}}
Fairness explanations centered on slant, opinion, and whether the chatbot pushed one side, which is not surprising because the context of this study is political fact-checking.
Under \textsc{No Citation}, participants praised answers that ``\textit{didn't seem to lean left or right},'' and  that ``\textit{gave both side[s]},''. A participant explained their reasoning process: ``\textit{I thought about if the answers were fair or not. I thought they were. Did it explain why it answered a certain way? Did the answer have a certain angle it was trying to convey or a slant? I didn't see any. I thought it was clear and informative and did not introduce any bias into its answers.}''
Others located fairness in the absence of opinionated voice: ``\textit{It didn't speak of anything that would be considered an opinion. The only thing I saw was factual events, which points to a fair response.}''

When source names were visible, however, evaluation on fairness intensified regarding \textit{balance and bias}.
Participants noticed that ``\textit{the sources were more left-leaning}'' (\textsc{Left}, \textsc{Congruent}) or that the system ``\textit{mostly took information from right leaning sources which is unfair}'' (\textsc{Right}, \textsc{Incongruent}).
Some treated lean as unfairness outright: ``\textit{The chatbot used liberal sources so the answers were skewed [\ldots{}] I don't think using liberal media is impartial}'' (\textsc{Left}, \textsc{Congruent}). However, others separated prose neutrality from source lean: ``\textit{The responses were neutral and seemed objective; however, the sources were more left-leaning. This does not mean that the responses were unfair}'' (\textsc{Left}, \textsc{Congruent}).
A balanced set of sources could support fairness as multiperspectival evidence: the chatbot ``\textit{evaluate[d] claims using sources from different perspectives, which made the process seem balanced}'' (\textsc{Balanced}).
Source quality also entered fairness evaluation under partisan conditions. For example: ``\textit{The addition of Snopes\ldots{} gave me more confidence the chatbot was fair. It was helpful to see other sources than right leaning news outlets}'' (\textsc{Right}, \textsc{Moderate}).
These accounts align with the quantitative drop in perceived fairness under politically incongruent citations: participants treated named sources as fairness-relevant.

\paragraph{\textbf{Trust as a verification relationship, not a single response}}
Trust explanations were more conditional than those for transparency or fairness.
Many participants refused to fully trust the chatbot without independent checking: ``\textit{without hopping off the quiz and doing my own independent searches, I can't say `It's trustworthy.' [\ldots{}] Over time, if it repeatedly comes out with answers that I also would agree with, I'll trust it more}'' (\textsc{No Citation}).
Missing source citations reduced perceived trustworthiness of the chatbot:``\textit{I somewhat didn't trust its verification process because it didn't give me sources to check with}'' (\textsc{No Citation}), while the presence of sources supported perceived trustworthiness of the chatbot: ``\textit{By providing reputable news sources, I felt that it backed up its answers with data and showed where it got it from. [\ldots{}] But, since it did provide a source, this is the same process I would do myself to fact-check something.}'' (\textsc{Citation}).
However, trust often remained incomplete: ``\textit{Decent amount, if i don't get any sources at all I'm more skeptical since i can't verify myself, but because i could I was more trusting of it but never fully do to me constantly catching Gemini in hallucinations.} [sic]'' citing prior experience with model hallucinations (\textsc{Citation}), or treated the chatbot ``\textit{[\ldots]similar to wikipedia, it's a good guide but not religion}'' (\textsc{Left}, \textsc{Moderate}).

Under \textsc{Left} and \textsc{Right} conditions, verification-and-agency language intensified. Participants emphasized needing to ``\textit{verify every news article the chatbot found to really trust the chatbot}'' (\textsc{Right}, \textsc{Moderate}), appreciated sources they ``\textit{could use to manually fact-check myself}'' (\textsc{Left}, \textsc{Congruent}). Perceived source quality further gated trust when outlets were named: ``\textit{The sources used were reliable in my opinion, so my trust in its verification process was high}'' (\textsc{Left}, \textsc{Congruent}).

Together, these accounts help interpret why citations more readily raised perceived transparency and fairness than trust in the chatbot: transparency and fairness were judged from what a response showed in the moment, whereas trust required an ongoing verification relationship. Visible citations in a single session can boost the chatbot's trustworthiness but only partially.


\section{Discussion}

\begin{figure}[ht!]
  \centering
  \includegraphics[width=0.8\linewidth]{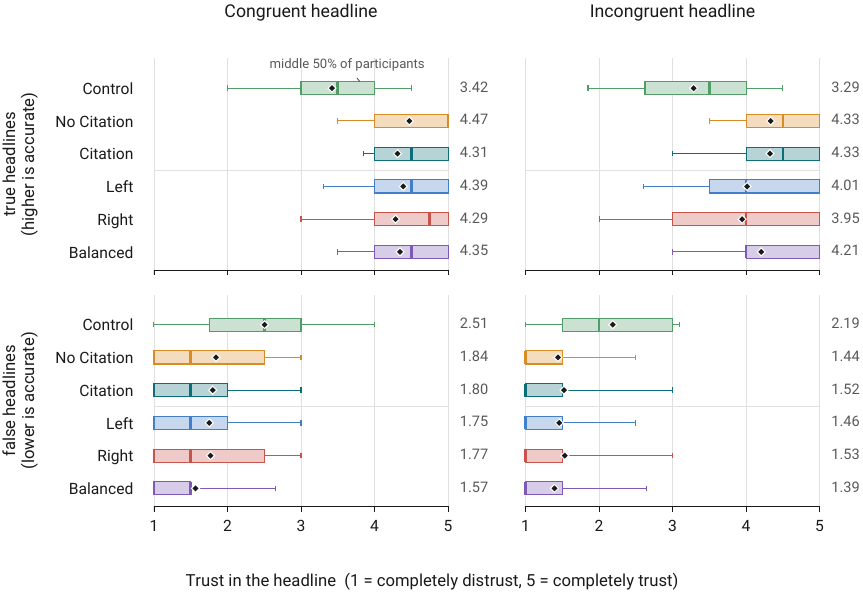}
  \caption{Trust in the headlines across both studies, by interface condition (rows), headline veracity (top versus bottom half), and the congruence between the headline's political slant and the participant's own political leaning (columns). In the AI conditions, we only show trust in headlines when verdicts were correct. Each box spans the interquartile range of participants' mean trust, the heavy rule inside it is the median, the diamond is the mean, which is printed at the right of each row, and the whiskers reach the 10th and 90th percentiles.
  }
  \Description{Box plots of trust in headlines on a 1 to 5 scale, split into congruent headlines on the left and incongruent headlines on the right, and into true headlines above and false headlines below. Rows are Control, No Citation, Citation, Left, Right, and Balanced. Printed means for true congruent headlines are Control 3.42, No Citation 4.47, Citation 4.31, Left 4.39, Right 4.29, and Balanced 4.35. Printed means for true incongruent headlines are 3.29, 4.33, 4.33, 4.01, 3.95, and 4.21. Printed means for false congruent headlines are 2.51, 1.84, 1.80, 1.75, 1.77, and 1.57. Printed means for false incongruent headlines are 2.19, 1.44, 1.52, 1.46, 1.53, and 1.39. In every AI row, true-headline means are higher than Control and false-headline means are lower than Control.}
  \label{fig:overview_trust}
\end{figure}

In this paper, we examined how differing presentations of source citations impacted the effectiveness of LLM-generated fact-checking information and users perceptions of the LLM chatbot. Specifically, we used two between-subjects studies to examine the \textit{presence} of source citations and the \textit{distribution} of source citations. We found that when the chatbot used in-text citations, participants perceived the chatbot as more transparent and fair. However, these perceptions of transparency and fairness did not translate into trusting the chatbot more nor into a higher effectiveness of the fact-checking information presented. 
Further, while the fact-checking information from the chatbots increased participants' trust in true headlines and decreased participants' trust in false headlines compared to having no AI assistance, this effectiveness did not significantly differ when source citations were present and when they were not. 


Although the \textit{presence} of source citations did not affect the effectiveness of LLM chatbot fact-checking, their \textit{distribution} did. Citing exclusively right-leaning sources reduced effectiveness among left-leaning participants, and vice versa. However, this effect was weaker when the fact-checked headline aligned with participants' political views. These findings reflect established effects of political congruency on news perceptions: political alignment can outweigh veracity in predicting belief \cite{schwalbe2024politics}, increase the perceived credibility of news sources \cite{robertson2021trust}, and heighten susceptibility to misinformation \cite{traberg2022birds}.


Still, all AI conditions significantly improved headline trust calibration over control when the AI verdict was correct, regardless of headline veracity or political congruency (Figure \ref{fig:overview_trust}). Across conditions, participants trusted politically congruent headlines more, particularly when source political orientation was manipulated (\textsc{Left} and \textsc{Right}). Nevertheless, all conditions improved judgments, suggesting that conversational LLMs can persuasively fact-check both politically congruent false headlines and incongruent true headlines, even when their sources are ideologically skewed.

Our qualitative analysis helps explain citations' limited impact on chatbot trust. Although presented citations increased perceived transparency and fairness, participants emphasized the need to independently evaluate the chatbot's information and gain more experience using it before developing trust. This suggests that trust in conversational LLMs develops through repeated interactions, reflecting the concept of ``continuous trust'' in information systems \cite{hoehle2012role, kahr2024understanding}. Prior trust beliefs and subsequent reliance can also reinforce one another over time \cite{kahr2024understanding}. Thus, transparency features like citations may support trust-building, but trust itself takes time to develop.

\subsection{The Impact of Citations in LLM-generated Text}

Our results suggest that citations in LLM-generated outputs can influence user perceptions, though these effects may be small and require repeated interactions to strengthen. Combined with the results from prior work, our findings suggest that trust in conversational LLMs depends not only on interface features like citations but also on task context. Recall that the work by \citet{ding2025citations} demonstrated the presence of citations increased users' perceived trustworthiness of the LLM-generated output, even when those citations were random. This study asked about perceptions of the chatbot's specific generated output during a generic question-answering task. However, the work by \citet{lenz2025effects} showed that citations had \textit{no impact} on the perceived trustworthiness of the chatbot during a political question-answering task. Similarly, our results showed a limited impact of citations on users' trust in the chatbot and on the effectiveness of specific generated outputs. Thus, citations may increase users' trust in LLMs but that boost does not outweigh the strength of prior beliefs, such as those commonly found in politics. This implication reflects the qualitative results from \citet{ou2026trust} that found that the \textit{personal significance} of the task influenced whether users accepted AI-generated outputs at face value or sought to verify their credibility.


Our results suggest two design implications. First, our findings highlight the importance of considering source diversity when designing citation systems for LLMs. Because the political distribution of cited sources influenced both perceived fairness and fact-checking effectiveness, systems should avoid relying exclusively on sources representing a single ideological perspective. However, source diversity should not come at the expense of source quality or evidentiary relevance. Rather, citation systems should prioritize credible, relevant evidence while making the ideological composition of cited sources transparent to users. Second, beyond displaying citations, LLM interfaces should make it easier for users to evaluate the relevance and credibility of cited sources. While it remains an open question of how best to do this, data from our experiments showed that users did not click citations often, rather participants used citations as quick heuristics. This finding reflects prior research that showed that when users interacted with cited conversational responses, they treat sources as glanceable cues rather than material to inspect \cite{he2026not, he2026seeing}.

\subsection{Fact-checking using Conversational LLMs}

Study 2 of this paper has some similarities to the recent LLM intervention work by \citet{he2026effectiveness}, but it also differs in the experimental manipulation, setup, and measures. The goal of Study 2 in this paper was to examine the impact of differing political distributions of the underlying data sources on both perceptions of the chatbot as well as intervention effectiveness. The work by \citet{he2026effectiveness} focused on the impact of users' perceived political congruency with the chatbot on intervention effectiveness, measured as shifts in trust in true and false news headlines.
Our experimental manipulations are similar in that both change the underlying news sources that can be used by the chatbot. However, \citet{he2026effectiveness} also manipulated the political orientation of chatbots by ``instructing the model to convey principles typically associated with either left-leaning or right-leaning viewpoints'' via differing system prompts. Despite these differences, the results of this paper as well as the results of  \citet{he2026effectiveness} suggest that conversational LLMs can shift trust in true and false political news headlines, as compared to having no assistance.

Our results are very similar to the results commonly found in studies on human fact-checking interventions. For example, it has been shown that belief congruency with the information being fact-checked can lessen the effectiveness of fact-checking interventions (e.g., \cite{horne2026evaluating}). Yet, it has also been shown that human fact-checkers can ``lower agreement with attitudinally congruent political misinformation'' \cite{hameleers2020misinformation}, even if those fact-checkers are partisan \cite{lee2025partisan}. This surprising result is similar to what we found in this paper with LLM fact-checkers: political congruency with the news being fact-checked lessens the effectiveness of interventions but still significantly shifts trust compared to having no intervention.

Given these similarities, it is still unclear if conversational LLMs are an improvement over human fact-checking efforts. Human-produced fact checks have been found more effective than ChatGPT-generated ones \cite{deverna_fact-checking_2024}, and AI attribution does not necessarily improve fact-check effectiveness relative to human attribution \cite{wang2025can}. Rather, LLMs' primary advantages are scalability, natural language explanations, and personalized follow-ups. However, their potential scale is also a liability as LLMs can be persuasive despite being sometimes unreliable \cite{quelle2024perils, si2024large, he2026effectiveness}. Study 1 illustrates this risk, as incorrectly labeling true headlines as false reduced trust regardless of whether citations were provided.


Perhaps even more importantly, LLMs \textit{need} professional human fact-checks and high quality journalism to generate correct verdicts and explain those verdicts. LLMs are at most moderately accurate in the task of fact-checking out-of-the-box \cite{zhou2024correcting, deverna2026large}. The best performing models have access to curated high-quality information beyond web search \cite{deverna2026large}. Hence, how accurate an LLM is at fact-checking depends heavily on the configuration of the model and the human-generated information it has access to. This dependency suggests that it is crucial to consider who has power to configure and deploy these models to the public \cite{kroger2025don}.

\subsection{Limitations and Future Work}
We used a web-based conversational LLM to study fact-checking in a setting that approximates real-world interactions. This increased ecological validity but limited experimental control, introducing potential noise from dynamically generated responses, real-time information, and varied user prompts. We lessened these effects through repeated measures and headline randomization, which helped balance sources of variation across conditions. Future work should further examine the tradeoff between realism and experimental control, particularly how user prompts and generated responses influence fact-checking effectiveness.

The partisan conditions in Study~2 combined restricted retrieval, generated explanations, and outlet badges colored red or blue to signal political leaning. Thus, observed effects may reflect differences in information, explanations, outlet familiarity or reputation, or color cues rather than political congruence alone. Although comparable verdict accuracy and shared source pools between \textsc{Congruent} and \textsc{Incongruent} participants rule out uniformly weaker evidence or less reputable sources, they cannot disentangle reactions to outlets from reactions to their colors or preexisting attitudes toward specific outlets, which were not measured. Future work could hold generated responses constant, independently manipulate source identity and color coding, and measure outlet familiarity and trust.

\section{Conclusion}
Across two between-subjects experiments, we examined how citation presentation influences perceptions of LLM fact-checkers and fact-checking effectiveness. Citations improved perceived transparency and fairness but did not independently improve trust in the chatbot nor fact-checking effectiveness. Instead, the political orientation of cited sources mattered more than the mere presence of citations. Politically incongruent citations reduced fact-checking effectiveness and perceived fairness, with effects moderated by headline congruency. These findings suggest that the persuasiveness and perceived credibility of LLM fact-checkers depend not simply on citation presence but on source selection and presentation.

\section{Generative AI Usage Statement}
During the preparation of this work, Gemini 3 to assist with data processing code and latex table formatting.

\bibliographystyle{ACM-Reference-Format}
\bibliography{scibib}

\appendix

\begin{table}[ht]
  \centering
  \caption{Linear Model Results for Perceptions of the Chatbot in Study 2, with each citation distribution compared to the neutral \textsc{Citation} interface ($n=489$). Outcomes are rank inverse-normal transformed, so coefficients are in standard deviations of the normalized outcome. The three condition contrasts form one family per outcome and their $p$-values are Holm-corrected within each outcome; covariate $p$-values are uncorrected.}
  \label{tab:study2_perceptions_source}
  \small
  \setlength{\tabcolsep}{2.5pt}
  \begin{tabular}{l r c c r c c r c c}
    \toprule
    & \multicolumn{3}{c}{(a) Transparency} & \multicolumn{3}{c}{(b) Fairness} & \multicolumn{3}{c}{(c) Trust} \\
    \cmidrule(lr){2-4} \cmidrule(lr){5-7} \cmidrule(lr){8-10}
    Predictors & \multicolumn{1}{c}{Estimate} & \multicolumn{1}{c}{95\% CI} & \multicolumn{1}{c}{$p$} & \multicolumn{1}{c}{Estimate} & \multicolumn{1}{c}{95\% CI} & \multicolumn{1}{c}{$p$} & \multicolumn{1}{c}{Estimate} & \multicolumn{1}{c}{95\% CI} & \multicolumn{1}{c}{$p$} \\
    \midrule
    (Intercept) & -0.040 & [-0.270, 0.189] & 0.731 & 0.095 & [-0.132, 0.322] & 0.412 & -0.077 & [-0.305, 0.150] & 0.506 \\
    \addlinespace
    \multicolumn{10}{l}{\textit{Main Effects}} \\
    \textsc{Left} (vs.\ \textsc{Citation}) & -0.011 & [-0.245, 0.223] & 1.000 & -0.185 & [-0.416, 0.047] & 0.236 & -0.133 & [-0.366, 0.099] & 0.785 \\
    \textsc{Right} (vs.\ \textsc{Citation}) & -0.020 & [-0.260, 0.220] & 1.000 & -0.322 & [-0.559, -0.084] & \textbf{0.025} & -0.123 & [-0.362, 0.116] & 0.785 \\
    \textsc{Balanced} (vs.\ \textsc{Citation}) & 0.094 & [-0.142, 0.329] & 1.000 & 0.079 & [-0.153, 0.312] & 0.504 & 0.102 & [-0.131, 0.336] & 0.785 \\
    Political Spectrum (PS) & -0.016 & [-0.060, 0.027] & 0.459 & -0.039 & [-0.082, 0.004] & 0.073 & -0.021 & [-0.064, 0.022] & 0.329 \\
    \addlinespace
    \multicolumn{10}{l}{\textit{Control Variables}} \\
    Age & 0.009 & [-0.075, 0.094] & 0.833 & 0.026 & [-0.057, 0.110] & 0.538 & -0.020 & [-0.104, 0.063] & 0.633 \\
    Sex (Male) & -0.094 & [-0.263, 0.075] & 0.276 & 0.055 & [-0.112, 0.222] & 0.517 & 0.138 & [-0.029, 0.306] & 0.106 \\
    AI Incorrect Verdicts & 0.029 & [-0.051, 0.109] & 0.475 & -0.027 & [-0.106, 0.052] & 0.503 & 0.020 & [-0.059, 0.100] & 0.614 \\
    \bottomrule
  \end{tabular}
\end{table}

\begin{table}[ht]
  \centering
  \caption{Linear Mixed Model Results for Intervention Effectiveness in Study 2 (\textsc{Citation} as reference). Congruence (7 = participant and headline at the same position) and political spectrum are centered at the scale midpoint (4), so each condition coefficient is that condition's effect for a politically moderate participant reading a headline neither congruent nor incongruent with them. Columns (a) and (b) cover trials on which the chatbot returned the correct verdict; column (c) covers true headlines the chatbot wrongly called false, where a higher rating means the participant resisted the mistaken verdict.}
  \label{tab:study2_effectiveness_source}
  \footnotesize
  \setlength{\tabcolsep}{2.5pt}
  \begin{tabular}{l r c c r c c r c c}
    \toprule
    & \multicolumn{3}{c}{(a) Accepting Truths ($n=1095$)} & \multicolumn{3}{c}{(b) Rejecting Falsehoods ($n=1817$)} & \multicolumn{3}{c}{(c) Resisting Incorrect Verdicts ($n=715$)} \\
    \cmidrule(lr){2-4} \cmidrule(lr){5-7} \cmidrule(lr){8-10}
    Predictors & \multicolumn{1}{c}{Estimate} & \multicolumn{1}{c}{95\% CI} & \multicolumn{1}{c}{$p$} & \multicolumn{1}{c}{Estimate} & \multicolumn{1}{c}{95\% CI} & \multicolumn{1}{c}{$p$} & \multicolumn{1}{c}{Estimate} & \multicolumn{1}{c}{95\% CI} & \multicolumn{1}{c}{$p$} \\
    \midrule
    (Intercept) & 4.214 & [4.032, 4.396] & \textbf{<0.001} & 4.322 & [4.151, 4.494] & \textbf{<0.001} & 2.383 & [2.078, 2.687] & \textbf{<0.001} \\
    \addlinespace
    \multicolumn{10}{l}{\textit{Main Effects}} \\
    Congruence Score (CS) & 0.022 & [-0.064, 0.109] & 0.612 & -0.068 & [-0.140, 0.003] & 0.062 & 0.063 & [-0.085, 0.212] & 0.401 \\
    \textsc{Left} (vs.\ \textsc{Citation}) & -0.306 & [-0.545, -0.067] & \textbf{0.012} & 0.136 & [-0.086, 0.359] & 0.230 & 0.255 & [-0.110, 0.620] & 0.170 \\
    \textsc{Right} (vs.\ \textsc{Citation}) & -0.280 & [-0.532, -0.028] & \textbf{0.029} & 0.067 & [-0.158, 0.293] & 0.558 & -0.201 & [-0.559, 0.157] & 0.272 \\
    \textsc{Balanced} (vs.\ \textsc{Citation}) & -0.000 & [-0.230, 0.230] & 1.000 & 0.104 & [-0.116, 0.324] & 0.356 & 0.300 & [-0.091, 0.691] & 0.132 \\
    Political Spectrum (PS) & -0.042 & [-0.109, 0.024] & 0.210 & -0.078 & [-0.146, -0.011] & \textbf{0.023} & -0.013 & [-0.122, 0.095] & 0.809 \\
    \addlinespace
    \multicolumn{10}{l}{\textit{Interaction Effects}} \\
    CS $\times$ \textsc{Left} & 0.153 & [0.032, 0.274] & \textbf{0.013} & -0.072 & [-0.174, 0.031] & 0.171 & -0.065 & [-0.274, 0.144] & 0.540 \\
    CS $\times$ \textsc{Right} & 0.111 & [-0.021, 0.242] & 0.098 & 0.019 & [-0.086, 0.124] & 0.722 & -0.021 & [-0.227, 0.186] & 0.843 \\
    CS $\times$ \textsc{Balanced} & 0.036 & [-0.085, 0.157] & 0.556 & 0.008 & [-0.094, 0.110] & 0.873 & -0.130 & [-0.345, 0.085] & 0.235 \\
    PS $\times$ \textsc{Left} & -0.104 & [-0.201, -0.007] & \textbf{0.036} & 0.089 & [-0.010, 0.188] & 0.077 & -0.030 & [-0.186, 0.125] & 0.703 \\
    PS $\times$ \textsc{Right} & 0.040 & [-0.061, 0.141] & 0.432 & 0.036 & [-0.064, 0.137] & 0.477 & -0.007 & [-0.159, 0.146] & 0.933 \\
    PS $\times$ \textsc{Balanced} & 0.059 & [-0.033, 0.152] & 0.208 & 0.044 & [-0.052, 0.141] & 0.368 & -0.030 & [-0.192, 0.132] & 0.715 \\
    \addlinespace
    \multicolumn{10}{l}{\textit{Control Variables}} \\
    Age & -0.025 & [-0.093, 0.043] & 0.463 & -0.039 & [-0.108, 0.030] & 0.270 & 0.068 & [-0.041, 0.177] & 0.221 \\
    Sex (Male) & 0.076 & [-0.059, 0.212] & 0.267 & 0.157 & [0.019, 0.295] & \textbf{0.025} & -0.009 & [-0.225, 0.207] & 0.932 \\
    Headline Length & 0.033 & [-0.029, 0.094] & 0.296 & 0.026 & [-0.031, 0.084] & 0.369 & -0.007 & [-0.173, 0.158] & 0.931 \\
    Headline Difficulty & -0.120 & [-0.183, -0.057] & \textbf{<0.001} & -0.120 & [-0.176, -0.063] & \textbf{<0.001} & -0.088 & [-0.236, 0.060] & 0.243 \\
    \bottomrule
  \end{tabular}
\end{table}

\end{document}